\documentclass[aps,pre,reprint,superscriptaddress,amsmath,amssymb,longbibliography,floatfix]{revtex4-2}
\usepackage[T1]{fontenc}
\usepackage{lmodern,microtype}
\usepackage{amsmath,amssymb,mathtools,bm}
\usepackage{booktabs,tabularx,seqsplit,array,longtable,enumitem,listings}
\usepackage{graphicx,xcolor}
\definecolor{prlblue}{RGB}{15,86,132}
\usepackage{needspace}
\usepackage{amsthm}
\usepackage{hyperref}
\hypersetup{
  colorlinks=true,
  linkcolor=prlblue,
  citecolor=prlblue,
  urlcolor=prlblue,
  pdfborder={0 0 0},
  bookmarksnumbered=true
}

\newtheorem{theorem}{Theorem}[section]
\newtheorem{proposition}[theorem]{Proposition}

\newcommand{\degreegridtable}{table*}
\begin{document}
\setcounter{secnumdepth}{2}
\title{Critical temperature of the inverse-square Ising chain from an exact high-temperature series}
\author{Marco Picco}
\affiliation{Sorbonne Universit\'e and CNRS, UMR 7589, Laboratoire de Physique Th\'eorique et Hautes \'Energies (LPTHE), F-75005 Paris, France}
\author{M.~A.~Rajabpour}
\affiliation{Instituto de F\'isica, Universidade Federal Fluminense, Av. Gal. Milton Tavares de Souza s/n, Gragoat\'a, 24210-346 Niter\'oi, RJ, Brazil}
\affiliation{Theoretical Physics III, Center for Electronic Correlations and Magnetism, Institute of Physics, University of Augsburg, D-86135 Augsburg, Germany}
\date{\today}
\begin{abstract}
Despite decades of study, critical-temperature estimates for the inverse-square Ising chain with interaction $J/r^2$ remain discrepant. The expected Kosterlitz--Thouless (KT) essential singularity complicates the determination of its critical parameters. We extend the exact zero-field high-temperature susceptibility to order 45 by rational finite-ring reconstruction. The discrete curvature of the logarithmic-susceptibility coefficient ratios yields coupled representations of the critical temperature $T_c$ and essential-singularity exponent $\sigma$. Curvature Pad\'e continuation yields $T_c/J\simeq1.52533$ and effective exponents in the range $(0.49947-0.50051)$, supporting the KT prediction $\sigma=1/2$ without imposing it. Assuming the KT exponent, convergence to the physical parameters, and a nonnegative curvature tail, we obtain $1.52524922<T_c/J\le1.52535129$. Monte Carlo simulations of periodically imaged rings up to $2^{24}$ spins give $T_c/J=1.5252(2)$ from KT finite-size scaling.
\end{abstract}
\maketitle

\section{Introduction}\label{sec:intro}
Marginal critical points pose a central challenge in statistical physics: establishing how universal long-distance scaling emerges in a particular microscopic response. The Berezinskii--Kosterlitz--Thouless (BKT) mechanism exemplifies this difficulty through essential singularities \cite{Berezinskii1971,KosterlitzThouless1973}, while nonlinear scaling fields and logarithmic corrections complicate observable-level predictions \cite{Cardy1996,AharonyFisher1983}. High-precision numerical investigations still confront these effects \cite{ThammEtAl2025}, while experiments on atomic gases, superconducting films, and dipolar Bose systems probe related equilibrium and dynamical phenomena \cite{HadzibabicEtAl2006,SunamiEtAl2023,WeitzelEtAl2023,HeEtAl2025}. More broadly, algebraically decaying interactions introduce distinct universality regimes and nontrivial crossover boundaries \cite{FisherMaNickel1972,Sak1973,YamazakiSuzuki1977,DefenuEtAl2023}; recent investigations of long-range BKT physics further highlight the importance of correctly identifying the excitations entering an effective description \cite{GiachettiEtAl2021,GiachettiEtAl2022,WaltherEtAl2026}. The connection between microscopic response functions and their predicted critical scaling thus remains a fundamental theoretical and quantitative problem.

The one-dimensional ferromagnetic Ising chain with pair interaction $J/r^2$ ($J>0$) is marginal: its interaction law lies at the boundary between a regime supporting finite-temperature order and one without a positive-temperature ferromagnetic transition. Ordering for sufficiently slowly decaying interactions and the exceptional character of the inverse-square case were established in early studies \cite{Dyson1969,Thouless1969}. The existence of the boundary transition and the discontinuity of its magnetization were subsequently proved rigorously \cite{FrohlichSpencer1982,AizenmanEtAl1988}. Further rigorous work clarified the structure of correlations and intermediate behavior \cite{Imbrie1982,ImbrieNewman1988}. Numerical studies subsequently supported saturation of the rigorous lower bound on the scaled magnetization jump \cite{LuijtenMessingfeld2001,FukuiTodo2009}, and a recent preprint reports a proof of this saturation for general ferromagnetic inverse-square tails \cite{Bhattacharya2026}. Neither the existence of the transition nor the magnetization jump alone determines the singular approach of the disordered-phase susceptibility.

A reversed interval creates two domain walls whose interaction energy grows logarithmically with their separation. This mechanism underlies the Coulomb-gas representation and marginal renormalization-group (RG) treatment of long-range ferromagnetic chains \cite{AndersonYuval1969,AndersonYuvalHamann1970,Kosterlitz1976,Cardy1981}. The corresponding KT description predicts an essential singularity of the zero-field susceptibility $\chi$: $\log\chi\sim C t^{-\sigma}$ as $t=(T-T_c)/T_c\downarrow0$, with $C>0$ and $\sigma=1/2$ \cite{BhattacharjeeEtAl1981}. Higher-order flow analyses further demonstrate the importance of corrections to the asymptotic scaling description \cite{AmitGoldschmidtGrinstein1980,PelissettoVicari2013}. Relating these predictions to the lattice susceptibility involves the microscopic wall fugacity, magnetic scaling fields, and potentially slow corrections. The universal form of the flow and the quantitative singularity of a particular observable are closely related, but distinct, statements.

The wider literature on long-range criticality reveals how difficult asymptotic crossover behavior can be to identify. RG studies of fixed-point stability and continuum descriptions \cite{Sak1977,Yamazaki1978,HonkonenNalimov1989,DefenuTrombettoniCodello2015} have been extended by field-theoretical and bootstrap analyses \cite{BehanEtAl2017,BehanEtAl2024}. Two-dimensional long-range Ising studies questioned conventional crossover predictions \cite{Picco2012,BlanchardPiccoRajabpour2013}, while subsequent work identified strong subleading and finite-size effects and supported the conventional boundaries \cite{AngeliniEtAl2014,BrezinParisiRicci2014,HoritaEtAl2017,LuijtenBlote2002}. Related long-range XY studies probe marginal regimes \cite{XiaoEtAl2025,YaoEtAl2025}; near the inverse-square endpoint, dual theories now describe the neighboring $1/r^{1.99}$ Ising chain \cite{BenedettiLauriaMazacVanVliet2025,BenedettiLauriaMazacVanVliet2026}. Functional RG and bootstrap sum rules provide complementary perspectives \cite{PagniEtAl2026,GhoshEtAl2026}.

Despite more than half a century of analytical and numerical investigations, the quantitative characterization of the inverse-square Ising transition remains challenging. Early finite-system calculations and an eight-order susceptibility series approached the transition from the disordered side \cite{NagleBonner1970,AndersonYuval1971,Matvienko1985}; rigorous temperature bounds, finite-range scaling, approximate RG, and transfer-matrix extrapolation supplied other estimates \cite{Vigfusson1986,GlumacUzelac1989,Cannas1995,MartinezHerrera2022}. Large-scale simulations obtained $T_c/J=1.5262(5)$ \cite{LuijtenMessingfeld2001} and $1.52780(9)$ \cite{FukuiTodo2009} from KT finite-size scaling. A recent study of the wall-core energy and magnetization bimodality reports $T_c/J=1.557(3)$ from RG, $1.544(3)$ from susceptibility-like peaks and $1.5228(9)$ from Thouless-jump matching \cite{TowerEtAl2026}. The discrepancies between these estimates substantially exceed their quoted uncertainties. These estimates are compared in Appendix~\ref{sec:mc_previous}.

The marginal character of the transition complicates these extrapolations: the leading KT drift of a pseudocritical temperature $T_L$ on a ring of $L$ sites is $(T_L-T_c)/T_c=O((\ln L)^{-2})$. Subleading corrections also affect the extraction of the essential-singularity exponent. Boundary conditions, observables and correction ansatzes can therefore matter even at large sizes. In contrast, the thermodynamic-limit high-temperature coefficients do not require finite-size scaling at the transition.

High-temperature series methods probe critical singularities through coefficient asymptotics \cite{HunterBaker1973,ButeraComiMarchesini1989,Guttmann2015}. Here we determine the zero-field susceptibility through order 45 using the finite-ring reconstruction theorem established in Ref.~\cite{PaperI}. Coefficient ratios, logarithmic-derivative Pad\'e approximants, differential approximants, and correction-aware fits favor temperatures near the curvature Pad\'e estimate $T_c/J\simeq1.52533$, with greater sensitivity of the exponent to subleading terms.

We express the temperature and singularity exponent through a common generating function of the discrete curvature of the logarithmic-susceptibility coefficient ratios. The curvature controls both finite-order estimators and yields a conditional temperature enclosure when the unknown tail is nonnegative. Monte Carlo (MC) simulations of periodically imaged rings up to $2^{24}$ spins corroborate the series temperature; the critical jump relation then connects this estimate to the ordered-phase magnetization.

The paper is organized as follows. Section~\ref{sec:series} defines the model on periodically imaged rings and presents the exact susceptibility series through order 45; the finite-ring reconstruction is described in Appendix~\ref{app:reconstruction}, and the coefficients are listed in Appendix~\ref{app:coefficients}. Section~\ref{sec:critical} presents the joint determination of $T_c$ and $\sigma$ and the conditional temperature enclosure. The underlying identities, the complementary continuation methods and the dependence on corrections to scaling are given in Appendices~\ref{app:curvature_math}--\ref{app:corrections}. Section~\ref{sec:mc} presents the Monte Carlo determination of $T_c$ by the KT slope test, with methods and finite-size analysis in Appendix~\ref{app:mc}. Appendix~\ref{sec:jump} relates the critical temperature to the magnetization jump, compares our results with earlier estimates, and reports simulations with the minimal-image boundary conditions of Ref.~\cite{TowerEtAl2026}. Section~\ref{sec:conclusion} summarizes the results and open questions.

\section{Exact High-Temperature Expansion}\label{sec:series}
We consider $s_i=\pm1$, $J>0$, and $\beta=1/T$ ($k_B=1$), with
\begin{equation}
 H=-J\sum_{i<j}\frac{s_is_j}{(i-j)^2},\qquad x=\pi^2\beta J .
 \label{eq:hamiltonian}
\end{equation}
On a ring of $L$ sites, each spin interacts with all periodic images of the other spins, i.e.\ the ring describes the infinite chain restricted to $L$-periodic configurations, up to a configuration-independent self-image contribution to the energy per period. Summing the inverse-square coupling over the images gives, for $r\not\equiv0\pmod L$,
\begin{equation*}
 \frac{1}{\pi^2}\sum_{m\in\mathbb Z}\frac{1}{(r+mL)^2}=\frac{1}{L^2\sin^2(\pi r/L)} .
\end{equation*}
This periodically imaged kernel preserves the full translation invariance of the ring and approaches $1/(\pi^2r^2)$ at fixed $r$ with corrections in powers of $L^{-2}$, consistent with the finite-size polynomiality theorem used below. It is also the convention of the earlier simulations~\cite{LuijtenMessingfeld2001,FukuiTodo2009}; the minimal-image coupling $J/\min(r,L-r)^2$ of Ref.~\cite{TowerEtAl2026} is discussed in Appendix~\ref{sec:mc_binder}. We use the kernel and zero-field susceptibility
\begin{equation}
\begin{aligned}
 w_L(r)&=[L^2\sin^2(\pi r/L)]^{-1},\\
 \chi_L(x)&=L^{-1}\langle M^2\rangle_{L,0}
 =\sum_{n\ge0}A_{n,L}x^n,
\end{aligned}\label{eq:ringkernel}
\end{equation}
Here $M=\sum_i s_i$, $w_L(0)=0$, and the pair coupling is $J\pi^2 w_L(r)$. The Boltzmann weight is $\exp(xE_L)$, with $E_L=\sum_{i<j}w_L(i-j)s_is_j$. The susceptibility excludes the conventional factor $\beta$. The finite-size polynomiality theorem of Ref.~\cite{PaperI}, applied to the second reduced-field derivative of the free energy, gives
\begin{equation}
 A_{n,L}=\sum_{j=0}^{n}c_{n,j}L^{-2j},\qquad A_n=c_{n,0}.
 \label{eq:polyreconstruction}
\end{equation}
For consecutive sizes $L=1,\ldots,n+1$, evaluation of the interpolating polynomial at $L^{-2}=0$ gives
\begin{equation}
 A_n=\sum_{L=1}^{n+1}\frac{2(-1)^{n+1-L}L^{2n+2}}
 {(n+1-L)!(n+1+L)!}A_{n,L}.
 \label{eq:interpolation_main}
\end{equation}
The one-site ring has $A_{n,1}=0$ for $n\ge1$; its inclusion follows from the polynomial extension (Appendix~\ref{app:interpolation}). The finite-ring calculation (Appendix~\ref{app:reconstruction}) yields
\begin{equation}
\begin{aligned}
 \chi(x)&=\lim_{L\to\infty}\chi_L(x)\\
 &=1+\frac{x}{3}+\frac{4x^2}{45}+\frac{61x^3}{2835}\\
 &\quad+\frac{208x^4}{42525}+\cdots+A_{45}x^{45}+O(x^{46}),
\end{aligned}\label{eq:chi_series}
\end{equation}
The limit is understood coefficientwise. Appendix~\ref{app:coefficients} lists the rational coefficients.  Rational arithmetic avoids roundoff in the logarithmic coefficients and their sensitive second differences.

\section{Joint Determination of \texorpdfstring{$T_c$ and $\sigma$}{Tc and sigma}}\label{sec:critical}
\textit{Coupled critical estimators.---}Taking the logarithm converts the expected essential singularity into an algebraic one:
\begin{equation}
\begin{aligned}
 F(x)&=\log\chi(x)=\sum_{n\ge1}b_nx^n,\\
 F(x)&\sim C(1-\lambda x)^{-\sigma},\qquad x\uparrow x_c,
\end{aligned}\label{eq:essential_form}
\end{equation}
where $x_c=\pi^2J/T_c$, $\lambda=x_c^{-1}$ and $C>0$. The logarithmic coefficients follow from the recurrence in Appendix~\ref{app:log_coefficients}. We do not fix $\sigma$ to the value $\sigma=1/2$ predicted by the KT renormalization-group flow~\cite{Kosterlitz1976,BhattacharjeeEtAl1981}, for which the correlation length diverges as $\log\xi\sim b\,t^{-1/2}$ and $\log\chi$ inherits the same exponent. Under singularity-transfer assumptions, including dominance of the physical singularity, and additional regularity of the ratios,
\begin{equation}
\begin{aligned}
 b_n&\sim C\lambda^nn^{\sigma-1}/\Gamma(\sigma),\\
 u_n&\equiv n\frac{b_n}{b_{n-1}}=\lambda n+\lambda(\sigma-1)+\varepsilon_n.
\end{aligned}\label{eq:ratio_definitions}
\end{equation}
The ratio $u_n$ is defined for $n\ge2$ when $b_{n-1}\ne0$. We require $\varepsilon_n\to0$ and $n(\varepsilon_n-\varepsilon_{n-1})\to0$; the leading coefficient asymptotic alone does not imply these conditions. The slope and intercept of $u_n$ give the finite-order estimators ($n\ge3$)
\begin{equation}
\begin{aligned}
 \rho_n&=u_n-u_{n-1},\quad v_n=u_n-n\rho_n,\\
 T_n/J&=\pi^2\rho_n,\quad \sigma_n=1+v_n/\rho_n.
\end{aligned}\label{eq:joint_estimators}
\end{equation}
Under the stated assumptions the slope and intercept tend to $\lambda$ and $\lambda(\sigma-1)$, respectively, so $T_n\to T_c$ and $\sigma_n\to\sigma$.

\textit{Discrete-curvature representation.---}The second difference removes the affine part of $u_n$. For $n\ge4$ and maximum retained order $N\ge4$, introduce the curvature and its generating polynomial in an auxiliary variable $z$:
\begin{equation}
\begin{aligned}
 d_n&=u_n-2u_{n-1}+u_{n-2},\\
 D_N(z)&=\sum_{n=4}^N d_nz^{n-4}.
\end{aligned}\label{eq:curvature_generating_function}
\end{equation}
The exact relations
\begin{equation}
 \rho_n-\rho_{n-1}=d_n,\qquad v_n-v_{n-1}=-(n-1)d_n
 \label{eq:curvature_differences_main}
\end{equation}
can be summed from $\rho_3=19/105$ and $v_3=-17/105$, obtained from $b_1,b_2,b_3$ (Appendix~\ref{app:curvature}). With $D(z)=\sum_{n\ge4}d_nz^{n-4}$, the estimator limits yield
\begin{equation}
\begin{aligned}
 \frac{T_c}{J}&=\pi^2\left[\frac{19}{105}+D(1)\right],\\
 \sigma&=1-\frac{\frac{17}{105}+3D(1)+D'(1)}
 {\frac{19}{105}+D(1)}.
\end{aligned}\label{eq:curvature_tc_endpoint}
\end{equation}
The finite-order identities follow by replacing $(T_c,\sigma,D)$ with $(T_N,\sigma_N,D_N)$ (Appendix~\ref{app:endpoint_repr}). The assumed estimator limits ensure ordinary convergence of the sums for $D(1)$ and $D'(1)$, equal to their radial limits as $z\uparrow1$ (Appendix~\ref{app:endpoint_convergence}). The extra factor of $n-4$ in the derivative makes the exponent more sensitive to the tail.

\begin{figure}[t]
\centering\includegraphics[width=\columnwidth]{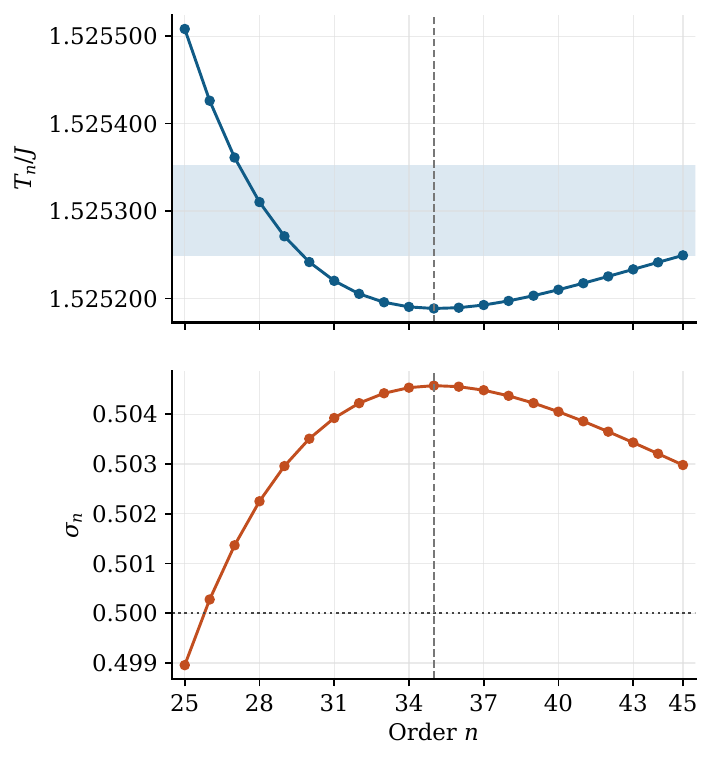}
\caption{Finite-order estimators $T_n/J$ (top) and $\sigma_n$ (bottom) for $25\le n\le45$. Both turn at $n=35$ (vertical dashed line). The horizontal line marks $\sigma=1/2$; the shaded band is the enclosure from Eq.~\eqref{eq:conditional_general_bound} assuming the physical estimator limits, $\sigma=1/2$ and a nonnegative unknown curvature tail.}\label{fig:curvature_progression}
\end{figure}

The two estimators obey
\begin{equation}
\begin{aligned}
 (T_n-T_{n-1})/J&=\pi^2d_n,\\
 \sigma_n-\sigma_{n-1}&=-\frac{u_{n-1}}{\rho_n\rho_{n-1}}d_n.
\end{aligned}\label{eq:reversal_main}
\end{equation}
Thus $T_n/(\pi^2J)$ and $\sigma_n$ are partial sums of rational telescoping series (Appendix~\ref{app:rational_series}). At order 45,
\begin{equation*}\begin{aligned}
 T_{45}/J&=1.5252492223854\ldots,\\
 \sigma_{45}&=0.5029776346981\ldots .
\end{aligned}\end{equation*}
In the range shown in Fig.~\ref{fig:curvature_progression}, $T_n$ is minimal and $\sigma_n$ maximal at $n=35$. Since $u_{n-1},\rho_n,\rho_{n-1}>0$ at the known orders, Eq.~\eqref{eq:reversal_main} explains the opposite trends: $d_n>0$ for $36\le n\le45$.

\textit{Evaluation of the critical parameters.---}We approximate $D$ in Eq.~\eqref{eq:curvature_tc_endpoint} by a Pad\'e function $P_p/Q_q$, with numerator and denominator degrees $p=N-4-q$ and $2\le q\le\lfloor(N-4)/2\rfloor$ for $28\le N\le45$. Its value and derivative at $z=1$ give estimates of $T_c$ and the effective exponent $\sigma_{\rm eff}$. At $N=45$, the separate medians over eleven accepted approximants are $T_c/J=1.5253303$ and $\sigma_{\rm eff}=0.50050$, with ranges $1.525330$--$1.525350$ and $0.49947$--$0.50051$. Table~\ref{tab:estimators}(a) gives the order dependence. Selection uses pole distances, near pole-zero cancellations and precision sensitivity, not the inferred critical parameters (Appendix~\ref{app:curvature_pade}). The ranges summarize the variation among the accepted approximants.

For comparison we analyze $H_k=\partial_x\log F^{(k)}$ ($k=1,2$), with $F^{(k)}$ the $k$th derivative, and $H_0=\partial_x\log(F/x)$. Their singular terms are $(\sigma+k)/(x_c-x)$ under regular singularity differentiation. We also use first- and second-order differential approximants (DA1, DA2) \cite{FisherAuYang1979,HunterBaker1979,Guttmann1987} and a direct fit of the stretched-exponential growth of $A_n$ with $\sigma=1/2$ (Appendix~\ref{app:saddle}). The pole-based methods select the candidate near the late-order ratio estimate; the degree-grid analysis additionally restricts $0.1<\sigma_{\rm eff}<1$ (Appendices~\ref{app:derivative_pade} and \ref{app:da}).

Table~\ref{tab:estimators}(b) shows that the temperature is more stable than the exponent. The curvature and derivative Pad\'e estimates support the KT essential singularity, whereas differential approximants are more dispersed. Free-exponent ratio fits with integer and half-integer corrections give $(T_c/J,\sigma_{\rm eff})\simeq(1.525664,0.473)$ and $(1.525052,0.635)$, respectively (Appendix~\ref{app:ratio_corrections}). Predicting withheld coefficients accurately does not resolve the correction dependence (Appendices~\ref{app:withheld_poles}--\ref{app:exponent_corrections}); a finite prefix does not by itself fix the singularity (Appendix~\ref{app:finite_prefix}). The series thus favors a temperature near the curvature Pad\'e median and supports $\sigma=1/2$, with the latter less tightly constrained.

\begin{table}[!htbp]
\caption{Critical-parameter estimates. (a) Separate medians of $T_c/J$ and $\sigma_{\rm eff}$ over the accepted curvature Pad\'e approximants at input order $N$. (b) Order-45 logarithmic-derivative Pad\'e ($H_0,H_1,H_2$), first- and second-order differential approximants (DA1, DA2), and direct $A_n$ fit. Only the last row fixes the exponent.}\label{tab:estimators}
\begin{ruledtabular}\begin{tabular}{lccc}
\multicolumn{4}{l}{(a) Curvature Pad\'e}\\
$N$ & Accepted & $T_c/J$ & $\sigma_{\rm eff}$\\\hline
28 & 11/11 & 1.525393 & 0.49757\\
32 & 10/13 & 1.525342 & 0.49987\\
36 & 4/15 & 1.525340 & 0.49993\\
40 & 8/17 & 1.525333 & 0.50029\\
45 & 11/19 & 1.525330 & 0.50050\\\hline
\multicolumn{4}{l}{(b) Complementary methods, $N=45$}\\
\multicolumn{2}{l}{Method} & $T_c/J$ & $\sigma_{\rm eff}$\\\hline
\multicolumn{2}{l}{$H_1$ [21/22]} & 1.525322 & 0.50178\\
\multicolumn{2}{l}{$H_2$ [21/21]} & 1.525346 & 0.49767\\
\multicolumn{2}{l}{$H_0$ [21/22]} & 1.525234 & 0.52218\\
\multicolumn{2}{l}{DA1} & 1.525370 & 0.49321\\
\multicolumn{2}{l}{DA2} & 1.525558 & 0.37427\\
\multicolumn{2}{l}{$A_n$ stretched fit} & 1.525287 & $1/2$ fixed\\
\end{tabular}\end{ruledtabular}
\end{table}

\textit{Conditional temperature enclosure.---}Eliminating the limiting slope and intercept from Eq.~\eqref{eq:curvature_differences_main} gives
\begin{equation}
 \sum_{n>N}(n+\sigma-2)d_n=\rho_N(\sigma_N-\sigma).
 \label{eq:weighted_tail_main}
\end{equation}
For $N\ge3$, if additionally $d_n\ge0$ for every $n>N$, $\rho_N>0$, and $0<\sigma<1$, the weights are bounded below by $N+\sigma-1$. Hence
\begin{equation}
 T_N\le T_c\le T_N\left(1+\frac{\sigma_N-\sigma}{N+\sigma-1}\right).
 \label{eq:conditional_general_bound}
\end{equation}
The proof and sharpness of the bound are given in Appendix~\ref{app:curvature_enclosure}. At $N=45$, imposing the KT exponent gives the outward-rounded enclosure
\begin{equation*}
 1.52524922238<T_c/J\le1.52535128160.
\end{equation*}
Its width is approximately $1.02\times10^{-4}$. The enclosure assumes a nonnegative curvature tail, the KT exponent and convergence to the physical critical parameters.

Several complementary estimates in Table~\ref{tab:estimators}(b) lie outside this interval, since the corresponding extrapolations do not impose the hypotheses entering the enclosure. The inferred temperature depends on both the effective exponent and the assumed correction structure, as illustrated by the ratio fits in Appendix~\ref{app:ratio_corrections}. By contrast, all accepted order-45 curvature Pad\'e approximants yield temperatures within the conditional KT enclosure, although neither the KT exponent nor the nonnegativity of the curvature tail is imposed in their selection.

Our preferred series estimate is the order-45 curvature Pad\'e median, $T_c^{\rm series}/J\simeq1.52533$. The conditional KT enclosure constrains $T_c$ rather than quantifying the statistical uncertainty of this estimate.

\section{Monte Carlo Corroboration}\label{sec:mc}
We simulate the same periodically imaged rings, with pair couplings $J\pi^2 w_L(r)$, using a long-range Wolff cluster algorithm \cite{Wolff1989,LuijtenBlote1995,FukuiTodo2009} checked against small-ring exact enumeration (Appendix~\ref{sec:mc_method}). Sizes reach $L=2^{24}$ (Appendix~\ref{app:mc_statistics}). The sampled zero-field second moment is directly related to the series observable by $\chi_L=L\langle m^2\rangle_L$, $m=M/L$.

Let $K=x/\pi^2=\beta J$, $K_c=J/T_c$, $\beta_c=1/T_c$, and $m_c$ be the ordered-side spontaneous magnetization at criticality. The scaled jump is $\Psi_c=K_cm_c^2$ (Appendix~\ref{app:jump_relation}). Define
\begin{equation}
 \begin{aligned}\Psi_L(K)&=K\langle m^2\rangle_L,\\ Y_L(K)&=\frac{1}{2\Psi_L(K)-1}.\end{aligned}
 \label{eq:mc_psi}
\end{equation}
Leading KT finite-size scaling with $\Psi_c$ fixed at the saturated bound $1/2$ predicts $Y_L(K_c)=\ln L+\mathrm{const}$ \cite{Kosterlitz1976,WeberMinnhagen1988,LuijtenMessingfeld2001}. Define the local slope and pseudocritical coupling by
\begin{equation}
 s_L(K)=\frac{Y_{4L}(K)-Y_L(K)}{\ln4},\qquad s_L(K_L^*)=1.
 \label{eq:mc_local_slope}
\end{equation}
In the local KT scaling regime the slope increases with size for $K<K_c$ and decreases for $K>K_c$ (Appendix~\ref{sec:mc_slope}). These trends are seen at $K=0.655$ and $0.656$, respectively (Fig.~\ref{fig:mc_slope} in Appendix~\ref{app:mc}). Global fits of the leading KT scaling function are inadequate at the present precision, motivating the local analysis. We interpolate $\ln s_L$ using linear and quadratic schemes and compare weighted means with extrapolations in $1/\ln^2(2L)$ (Appendix~\ref{app:mc_interpolation}).

\begin{figure}[!htbp]
\centering\includegraphics[width=\columnwidth]{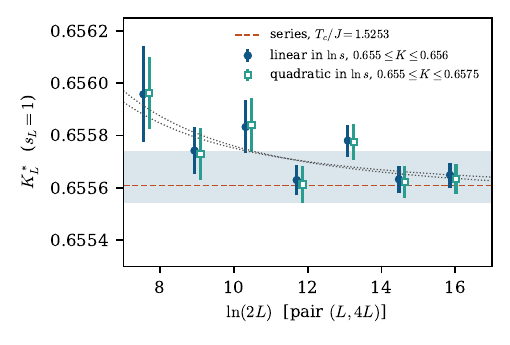}
\caption{Pseudocritical couplings $K_L^*$ from two interpolations of $\ln s_L$, plotted against $\ln(2L)$, with $2L$ the geometric mean of $L$ and $4L$. Dotted curves: fits $K_c+c/\ln^2(2L)$ with amplitude $c$. The shaded band represents the MC estimate in Eq.~\eqref{eq:mc_kc}; the dashed line uses the rounded series reference $T_c/J=1.5253$.}\label{fig:mc_kstar}
\end{figure}

Figure~\ref{fig:mc_kstar} shows the weak residual drift. We obtain
\begin{equation}
\begin{aligned}
 K_c&=0.65564\pm0.00003_{\rm stat}\pm0.00010_{\rm syst},\\
 T_c^{\rm MC}/J&=1.5252(2)\qquad(\Psi_c=1/2).
\end{aligned}\label{eq:mc_kc}
\end{equation}
The fixed-jump estimate agrees with the series value $T_c^{\rm series}/J\simeq1.52533$. Relaxing the jump and requiring minimal drift gives $\Psi_c=0.4986(10)$ and $T_c/J=1.5258(5)$ (Appendix~\ref{sec:mc_free_psic}). 
Appendix~\ref{sec:mc_previous} compares the earlier estimates. Simulations with the minimal-image boundary conditions of Ref.~\cite{TowerEtAl2026} up to $L=2^{22}$ reproduce their pseudocritical temperatures; with a free correction parameter, their extrapolation is consistent with Eq.~\eqref{eq:mc_kc} (Appendix~\ref{sec:mc_binder}).

\section{Conclusions}\label{sec:conclusion}
More than half a century after the recognition of its exceptional critical behavior, the inverse-square Ising transition still yields conflicting critical-temperature estimates. The essential singularity and logarithmically slow finite-size convergence make it a demanding test of KT predictions at the microscopic level.

Our exact high-temperature susceptibility through order 45 approaches this problem from the thermodynamic-limit disordered phase. The discrete curvature of the logarithmic-coefficient ratios relates the temperature and exponent estimators, explains their opposite finite-order reversal and yields a conditional analytical enclosure of the temperature. Curvature Pad\'e continuation gives $T_c/J\simeq1.52533$ and supports the KT exponent $\sigma=1/2$ without imposing it in the principal analysis. The sensitivity of the exponent to subleading corrections remains appreciable even at this order.

Monte Carlo simulations up to $2^{24}$ spins give $T_c^{\rm MC}/J=1.5252(2)$ using KT finite-size scaling, in agreement with the series temperature and disfavoring substantially higher estimates. If the critical jump equality $2\beta_cJm_c^2=1$ reported in Ref.~\cite{Bhattacharya2026} holds, the series gives $m_c\simeq0.8733$ (Appendix~\ref{app:jump_relation}). The same temperature scale therefore describes the susceptibility singularity and, through the jump relation, the ordered-side magnetization.

Several questions remain open. Assuming the KT exponent $\sigma=1/2$, the conditional enclosure of $T_c$ rests on two further unproven hypotheses: that the curvature coefficients $d_n$ are nonnegative beyond order 45, and that the finite-order estimators converge to the physical $T_c$ and $\sigma$. Deriving the large-order behavior of $d_n$ from the microscopic interactions and establishing these hypotheses, including the asymptotic exponent, would turn the enclosure into a rigorous bound. The behavior of the generating function $D(z)$ near $z=1$ is expected to encode the leading correction to KT scaling (Appendices~\ref{app:endpoint_branches} and \ref{app:branch_continuation}); obtaining it from the domain-wall description would relate the series coefficients directly to the marginal RG flow. Finally, the same methods could be extended to inverse-square chains with other local degrees of freedom, such as the Potts chain and its percolation limit, and to interactions decaying slightly faster or slower than $1/r^2$, where the change in the coefficient structure across the marginal case could be followed.

\begin{acknowledgments}

M.~A.~R. acknowledges partial support from CNPq and FAPERJ (grant E-26/210.062/2023).
OpenAI ChatGPT assisted with English-language editing, LaTeX formatting, and the design of algebraic and numerical checks during manuscript preparation. Anthropic Claude assisted with the development of the Monte Carlo and analysis codes, the finite-size scaling analysis, and the drafting of the Monte Carlo appendices. The authors remain responsible for the mathematical arguments, numerical results, and final manuscript.
\end{acknowledgments}
\clearpage
\appendix
\section{Exact Finite-Ring Reconstruction}\label{app:reconstruction}

\subsection{Field derivative and normalization}
Let $h$ denote the reduced field and $\phi_L=L^{-1}\log Z_L(x,h)$. The field-dependent expansion derived in Ref.~\cite{PaperI} is
\begin{equation}
 \phi_L=\log(2\cosh h)+\sum_{n\ge1}P_{n,L}(\tanh^2h)x^n.
 \label{eq:fieldconnection}
\end{equation}
The interaction coefficients are polynomials in $L^{-2}$ of degree at most $n$ at order $n$. Thus $A_{n,L}=2P'_{n,L}(0)$. For $r\not\equiv0\pmod L$, the periodic-image identity is $w_L(r)=\pi^{-2}\sum_{m\in\mathbb Z}(r+mL)^{-2}$. With independent uniform spins and expectation $\mathbb E_0$,
\begin{equation}
 \chi_L(x)=\frac{\mathbb E_0[M^2e^{xE_L}]}{L\mathbb E_0[e^{xE_L}]}.
 \label{eq:chiring}
\end{equation}

\subsection{Finite-ring coefficient extraction}
To obtain the exact ring coefficients used in the bulk reconstruction, we expand the finite-volume susceptibility in spin moments.  With $E_L$ and $M$ as defined in Sec.~\ref{sec:series}, write
\begin{equation}
\begin{aligned}
 z_{n,L}&=\frac{\mathbb E_0[E_L^n]}{n!},\qquad
 q_{n,L}=\frac{\mathbb E_0[M^2E_L^n]}{L\,n!},\\
 z_{0,L}&=q_{0,L}=1.
\end{aligned}
 \label{eq:finite_moments}
\end{equation}
Formal division of the numerator and denominator in Eq.~\eqref{eq:chiring} yields the exact triangular recurrence
\begin{equation}
 A_{0,L}=1,\qquad
 A_{n,L}=q_{n,L}-\sum_{j=1}^{n}z_{j,L}A_{n-j,L}.
 \label{eq:ringrec}
\end{equation}
A convenient check on the ring convention is the row sum
\begin{equation}
 \sum_{r=1}^{L-1}w_L(r)=\frac{L^2-1}{3L^2},\qquad
 A_{1,L}=\frac{L^2-1}{3L^2}.
 \label{eq:row_sum}
\end{equation}
A second explicit check is
\begin{equation}
 A_{2,L}=\frac{4}{45}
 \left(1-\frac{1}{L^2}\right)
 \left(1-\frac{4}{L^2}\right),
 \label{eq:secondorder_ring}
\end{equation}
whose bulk limit is $A_2=4/45$.  At $L=1$ the interaction is absent and $A_{n,1}=0$ for $n\geq1$.  At $L=2$, $\chi_2(x)=1+\tanh(x/4)$, giving an independent small-ring check.  The exact discrete Fourier symbol
\begin{equation}
 \widehat w_L(k)=\frac{L^2-1-6k(L-k)}{3L^2},\quad
 k=0,\ldots,L-1,
 \label{eq:fourier_ring}
\end{equation}
provides an additional verification of the finite-size normalization.

\subsection{Interpolation to the thermodynamic limit}\label{app:interpolation}
To recover each bulk coefficient without a numerical large-$L$ extrapolation, we interpolate the exact finite-ring data.  At order $n$, Eq.~\eqref{eq:polyreconstruction} is a polynomial of degree at most $n$ in $z=L^{-2}$.  For distinct ring sizes $L_1,\ldots,L_{n+1}$, evaluation of the Lagrange interpolant at $z=0$ gives
\begin{equation}
 A_n=\sum_{a=1}^{n+1}A_{n,L_a}
 \prod_{\substack{b=1\\b\ne a}}^{n+1}
 \frac{L_a^2}{L_a^2-L_b^2}.
 \label{eq:interpolation_general}
\end{equation}
For the consecutive ring sizes $L=1,\ldots,n+1$, this reduces to Eq.~\eqref{eq:interpolation_main}.
The exact weights $W_{n,L}$ multiplying $A_{n,L}$ obey
\begin{equation}
 \sum_{L=1}^{n+1}W_{n,L}=1,\qquad
 \sum_{L=1}^{n+1}W_{n,L}L^{-2j}=0\quad(1\leq j\leq n),
 \label{eq:weight_checks}
\end{equation}
which provides an exact check of the interpolation weights. The inclusion of $L=1$ follows from the polynomial extension established in Ref.~\cite{PaperI}.

\subsection{Modular reconstruction and uniqueness checks}
The rational finite-ring coefficients can be computed by evaluating their moments over prime fields and imposing conditions for unique reconstruction, avoiding floating-point cosecant values.  If $\omega$ is a primitive $L$th root of unity modulo an admissible prime $p$, Eq.~\eqref{eq:ringkernel} can be evaluated as
\begin{equation}
 w_L(r)=-\frac{4\omega^{r}}{L^2(\omega^{r}-1)^2}\pmod p,
 \qquad L\mid(p-1).
 \label{eq:root_unity}
\end{equation}
The primes are distinct and chosen to admit the required roots of unity, with $p>n$ so that $n!$, $L$, and the root-of-unity denominators are invertible.  Cyclic spin rotations and global spin reversal reduce the enumeration.  Residues are combined using the Chinese remainder theorem (CRT) and lifted to rational numbers.  The integer Fourier numerators in Eq.~\eqref{eq:fourier_ring}, Galois invariance of the spin averages, and the quotient recurrence imply the denominator multiplier
\begin{equation}
 D_{n,L}=6^n n!\,L^{3n},\qquad D_{n,L}A_{n,L}\in\mathbb Z.
 \label{eq:denmultiplier}
\end{equation}
The energy bound $|E_L|\leq(L^2-1)/(6L)<L/6$ yields, by a Cauchy estimate, $|A_{n,L}|<2L^{n+1}$.  Hence a sufficient CRT uniqueness condition for the modulus $M_p$ is
\begin{equation}
 M_p>4D_{n,L}L^{n+1}.
 \label{eq:crt_basic}
\end{equation}
A sharper Cauchy estimate follows by choosing the contour $|x|=7/(2L)$. On this contour $|xE_L|<7/12$, so the denominator of Eq.~\eqref{eq:chiring}, with the factor $L$ absorbed into the numerator, has modulus at least $2-e^{7/12}$, while the normalized numerator has modulus at most $Le^{7/12}$. Since $e^{7/12}/(2-e^{7/12})<9$, this gives the sufficient bounds
\begin{equation}
 |A_{n,L}|<9\left(\frac{2}{7}\right)^n L^{n+1},\quad
 M_p>18\left(\frac{2}{7}\right)^nD_{n,L}L^{n+1}.
 \label{eq:crt_sharper}
\end{equation}
The accompanying file \texttt{RECONSTRUCTION\_CHECKS.md} records the available finite-ring checks and their scope. The algebraic checks of the coefficient sequence do not constitute an independent microscopic reconstruction of every coefficient.
\onecolumngrid
\section{Exact High-Temperature Coefficients and Rational Sequences}\label{app:coefficients}
\subsection{Susceptibility coefficients}
Table~\ref{tab:exactcoeffs} gives the reduced fractions $A_0,\ldots,A_{45}$. The reconstruction method is described in Appendix~\ref{app:reconstruction}. The file \texttt{coefficients\_0\_45.csv} contains the same integers.
\par\medskip\refstepcounter{table}\label{tab:exactcoeffs}\noindent\textbf{Table \thetable. Exact susceptibility coefficients $A_n=p/q$, orders 0--45.}\par\smallskip
\noindent\begin{minipage}{\linewidth}\small\raggedright \textbf{$n=0$}\quad $p=$ \texttt{\seqsplit{1}}\par\hspace*{2em}$q=$ \texttt{\seqsplit{1}}\end{minipage}\par\smallskip
\noindent\begin{minipage}{\linewidth}\small\raggedright \textbf{$n=1$}\quad $p=$ \texttt{\seqsplit{1}}\par\hspace*{2em}$q=$ \texttt{\seqsplit{3}}\end{minipage}\par\smallskip
\noindent\begin{minipage}{\linewidth}\small\raggedright \textbf{$n=2$}\quad $p=$ \texttt{\seqsplit{4}}\par\hspace*{2em}$q=$ \texttt{\seqsplit{45}}\end{minipage}\par\smallskip
\noindent\begin{minipage}{\linewidth}\small\raggedright \textbf{$n=3$}\quad $p=$ \texttt{\seqsplit{61}}\par\hspace*{2em}$q=$ \texttt{\seqsplit{2835}}\end{minipage}\par\smallskip
\noindent\begin{minipage}{\linewidth}\small\raggedright \textbf{$n=4$}\quad $p=$ \texttt{\seqsplit{208}}\par\hspace*{2em}$q=$ \texttt{\seqsplit{42525}}\end{minipage}\par\smallskip
\noindent\begin{minipage}{\linewidth}\small\raggedright \textbf{$n=5$}\quad $p=$ \texttt{\seqsplit{166}}\par\hspace*{2em}$q=$ \texttt{\seqsplit{155925}}\end{minipage}\par\smallskip
\noindent\begin{minipage}{\linewidth}\small\raggedright \textbf{$n=6$}\quad $p=$ \texttt{\seqsplit{6445576}}\par\hspace*{2em}$q=$ \texttt{\seqsplit{28733079375}}\end{minipage}\par\smallskip
\noindent\begin{minipage}{\linewidth}\small\raggedright \textbf{$n=7$}\quad $p=$ \texttt{\seqsplit{794483}}\par\hspace*{2em}$q=$ \texttt{\seqsplit{17239847625}}\end{minipage}\par\smallskip
\noindent\begin{minipage}{\linewidth}\small\raggedright \textbf{$n=8$}\quad $p=$ \texttt{\seqsplit{1427126056}}\par\hspace*{2em}$q=$ \texttt{\seqsplit{153865640053125}}\end{minipage}\par\smallskip
\noindent\begin{minipage}{\linewidth}\small\raggedright \textbf{$n=9$}\quad $p=$ \texttt{\seqsplit{92187940738}}\par\hspace*{2em}$q=$ \texttt{\seqsplit{50230137584615625}}\end{minipage}\par\smallskip
\noindent\begin{minipage}{\linewidth}\small\raggedright \textbf{$n=10$}\quad $p=$ \texttt{\seqsplit{163180284104456}}\par\hspace*{2em}$q=$ \texttt{\seqsplit{455838498580386796875}}\end{minipage}\par\smallskip
\noindent\begin{minipage}{\linewidth}\small\raggedright \textbf{$n=11$}\quad $p=$ \texttt{\seqsplit{2169196075757626}}\par\hspace*{2em}$q=$ \texttt{\seqsplit{31452856402046688984375}}\end{minipage}\par\smallskip
\noindent\begin{minipage}{\linewidth}\small\raggedright \textbf{$n=12$}\quad $p=$ \texttt{\seqsplit{980169921276399488}}\par\hspace*{2em}$q=$ \texttt{\seqsplit{74568100875273321331640625}}\end{minipage}\par\smallskip
\noindent\begin{minipage}{\linewidth}\small\raggedright \textbf{$n=13$}\quad $p=$ \texttt{\seqsplit{703201365107966276}}\par\hspace*{2em}$q=$ \texttt{\seqsplit{283358783326038621060234375}}\end{minipage}\par\smallskip
\noindent\begin{minipage}{\linewidth}\small\raggedright \textbf{$n=14$}\quad $p=$ \texttt{\seqsplit{2233418848461825166096}}\par\hspace*{2em}$q=$ \texttt{\seqsplit{4807181759126245206286876171875}}\end{minipage}\par\smallskip
\noindent\begin{minipage}{\linewidth}\small\raggedright \textbf{$n=15$}\quad $p=$ \texttt{\seqsplit{104008742292202151682210899}}\par\hspace*{2em}$q=$ \texttt{\seqsplit{1204848000198606467277711209337890625}}\end{minipage}\par\smallskip
\noindent\begin{minipage}{\linewidth}\small\raggedright \textbf{$n=16$}\quad $p=$ \texttt{\seqsplit{5647503081909603721284854296}}\par\hspace*{2em}$q=$ \texttt{\seqsplit{354503353904589979795172721209033203125}}\end{minipage}\par\smallskip
\noindent\begin{minipage}{\linewidth}\small\raggedright \textbf{$n=17$}\quad $p=$ \texttt{\seqsplit{5770769290888194562877310482}}\par\hspace*{2em}$q=$ \texttt{\seqsplit{1975090114611287030287390875307470703125}}\end{minipage}\par\smallskip
\noindent\begin{minipage}{\linewidth}\small\raggedright \textbf{$n=18$}\quad $p=$ \texttt{\seqsplit{29232461785988988156405681144985528}}\par\hspace*{2em}$q=$ \texttt{\seqsplit{54860863433137233898769229598027299626220703125}}\end{minipage}\par\smallskip
\noindent\begin{minipage}{\linewidth}\small\raggedright \textbf{$n=19$}\quad $p=$ \texttt{\seqsplit{588696618350002504147514515154960566}}\par\hspace*{2em}$q=$ \texttt{\seqsplit{6089555841078232962763384485381030258510498046875}}\end{minipage}\par\smallskip
\noindent\begin{minipage}{\linewidth}\small\raggedright \textbf{$n=20$}\quad $p=$ \texttt{\seqsplit{68313973906305750728837068032686077686304}}\par\hspace*{2em}$q=$ \texttt{\seqsplit{3913605300164953369343958124142253621388234332275390625}}\end{minipage}\par\smallskip
\noindent\begin{minipage}{\linewidth}\small\raggedright \textbf{$n=21$}\quad $p=$ \texttt{\seqsplit{12256539104158950257467383961027786757576324}}\par\hspace*{2em}$q=$ \texttt{\seqsplit{3905984068790947933835235679374187127493951981207275390625}}\end{minipage}\par\smallskip
\noindent\begin{minipage}{\linewidth}\small\raggedright \textbf{$n=22$}\quad $p=$ \texttt{\seqsplit{958891116900011502426059688614244424532691536}}\par\hspace*{2em}$q=$ \texttt{\seqsplit{1706915038061644247085997991886519774714857015787579345703125}}\end{minipage}\par\smallskip
\noindent\begin{minipage}{\linewidth}\small\raggedright \textbf{$n=23$}\quad $p=$ \texttt{\seqsplit{306045390069363956900720634939955786682140561678}}\par\hspace*{2em}$q=$ \texttt{\seqsplit{3054721412346473339111980252403067889133934497869079498291015625}}\end{minipage}\par\smallskip
\noindent\begin{minipage}{\linewidth}\small\raggedright \textbf{$n=24$}\quad $p=$ \texttt{\seqsplit{226408270582749304536237395509530565846436025569449744}}\par\hspace*{2em}$q=$ \texttt{\seqsplit{12716734981005884541836374215208166351903119234135526962557037353515625}}\end{minipage}\par\smallskip
\noindent\begin{minipage}{\linewidth}\small\raggedright \textbf{$n=25$}\quad $p=$ \texttt{\seqsplit{140774515363398302301021752872069751444147421730520924}}\par\hspace*{2em}$q=$ \texttt{\seqsplit{44643856848212147859638335010837179746042865396433232953657684326171875}}\end{minipage}\par\smallskip
\noindent\begin{minipage}{\linewidth}\small\raggedright \textbf{$n=26$}\quad $p=$ \texttt{\seqsplit{40947078739545309869159907315059620398333346481443531888}}\par\hspace*{2em}$q=$ \texttt{\seqsplit{73550163630222526665581410391531358959915858268859248206059055328369140625}}\end{minipage}\par\smallskip
\noindent\begin{minipage}{\linewidth}\small\raggedright \textbf{$n=27$}\quad $p=$ \texttt{\seqsplit{2159872203697783004937208853939638735138181634683739451077364}}\par\hspace*{2em}$q=$ \texttt{\seqsplit{22039454464766802411970574359262895056543789327065399392791987738491058349609375}}\end{minipage}\par\smallskip
\noindent\begin{minipage}{\linewidth}\small\raggedright \textbf{$n=28$}\quad $p=$ \texttt{\seqsplit{891945785457162624072464355264965883595805960862581280121783424}}\par\hspace*{2em}$q=$ \texttt{\seqsplit{51848941090326390776324652229878167911083373768927835000083599725603199005126953125}}\end{minipage}\par\smallskip
\noindent\begin{minipage}{\linewidth}\small\raggedright \textbf{$n=29$}\quad $p=$ \texttt{\seqsplit{9480399768160671652708857607999321836292746720430596225283074186664}}\par\hspace*{2em}$q=$ \texttt{\seqsplit{3147801062534805510421445961528133452049782704885377790690075422941095814800262451171875}}\end{minipage}\par\smallskip
\noindent\begin{minipage}{\linewidth}\small\raggedright \textbf{$n=30$}\quad $p=$ \texttt{\seqsplit{20448593410020830442067083124950182320523005065622299923466015214043553806048}}\par\hspace*{2em}$q=$ \texttt{\seqsplit{38878849064433272756712227270848249129650373152066549426671257312076719531774370434284210205078125}}\end{minipage}\par\smallskip
\noindent\begin{minipage}{\linewidth}\small\raggedright \textbf{$n=31$}\quad $p=$ \texttt{\seqsplit{3562536976610022965186402105782691951824650578069551901536554575208875768647}}\par\hspace*{2em}$q=$ \texttt{\seqsplit{38878849064433272756712227270848249129650373152066549426671257312076719531774370434284210205078125}}\end{minipage}\par\smallskip
\noindent\begin{minipage}{\linewidth}\small\raggedright \textbf{$n=32$}\quad $p=$ \texttt{\seqsplit{14685701778285267635298121155020979326649099133215804034386802125650432454212264}}\par\hspace*{2em}$q=$ \texttt{\seqsplit{922011905563035063425430469728166228109658599301258219653508867155899403696029194849050045013427734375}}\end{minipage}\par\smallskip
\noindent\begin{minipage}{\linewidth}\small\raggedright \textbf{$n=33$}\quad $p=$ \texttt{\seqsplit{9891755078988836611361590412068326390081343353659663384908733810483185057717795106}}\par\hspace*{2em}$q=$ \texttt{\seqsplit{3580467273111045322501242651704782476942799431838562069544864054003847272360864092941213020801544189453125}}\end{minipage}\par\smallskip
\noindent\begin{minipage}{\linewidth}\small\raggedright \textbf{$n=34$}\quad $p=$ \texttt{\seqsplit{48046548511778443116980044290681305801263004399671962637403951178412561628670678472}}\par\hspace*{2em}$q=$ \texttt{\seqsplit{100472295929136475886514462165185222567272433036286180522942613760312040806044655669268732726573944091796875}}\end{minipage}\par\smallskip
\noindent\begin{minipage}{\linewidth}\small\raggedright \textbf{$n=35$}\quad $p=$ \texttt{\seqsplit{48599299057105499795115796730162884437013457461926647036220045746713922967551826840538822}}\par\hspace*{2em}$q=$ \texttt{\seqsplit{588281066815554940742256358747719412211323157199442283892171105556987367909798007954508505305128514766693115234375}}\end{minipage}\par\smallskip
\noindent\begin{minipage}{\linewidth}\small\raggedright \textbf{$n=36$}\quad $p=$ \texttt{\seqsplit{184912013031870903742622636800716408844953366697475282957823667403609486258817920536116155241815584}}\par\hspace*{2em}$q=$ \texttt{\seqsplit{12980943559298511835099198455715047026254462212529208829372624897189832959649713234094236017464578959947894513607025146484375}}\end{minipage}\par\smallskip
\noindent\begin{minipage}{\linewidth}\small\raggedright \textbf{$n=37$}\quad $p=$ \texttt{\seqsplit{649534268645430957855713447269213807435080970591854029689323869494405638945398100738490793952812}}\par\hspace*{2em}$q=$ \texttt{\seqsplit{264917215495887996634677519504388714821519636990392016925971936677343529788769657838657877907440386937712132930755615234375}}\end{minipage}\par\smallskip
\noindent\begin{minipage}{\linewidth}\small\raggedright \textbf{$n=38$}\quad $p=$ \texttt{\seqsplit{3035120380209503505604031900344068103984868196280030857981766595398180854368189270782196249038236176}}\par\hspace*{2em}$q=$ \texttt{\seqsplit{7204423675410674068480055142921851099571226527953710900301806817940357292605590844922300989692841322771081455051898956298828125}}\end{minipage}\par\smallskip
\noindent\begin{minipage}{\linewidth}\small\raggedright \textbf{$n=39$}\quad $p=$ \texttt{\seqsplit{49233879187078939801062698794942025633954892475816226350921145321191348581190531953680366422094934435142}}\par\hspace*{2em}$q=$ \texttt{\seqsplit{681271916017859571937679454480119005528753894162886763865239758124894006660662487068387548488324154005201775634072721004486083984375}}\end{minipage}\par\smallskip
\noindent\begin{minipage}{\linewidth}\small\raggedright \textbf{$n=40$}\quad $p=$ \texttt{\seqsplit{63033514443437319259566156917026410166324016936221640067069058535835545488453553288313520328040216658687315664}}\par\hspace*{2em}$q=$ \texttt{\seqsplit{5092728985606206104595033668061595605004232203883181498090923394904973290340616806144494150903481756538934963441774663142859935760498046875}}\end{minipage}\par\smallskip
\noindent\begin{minipage}{\linewidth}\small\raggedright \textbf{$n=41$}\quad $p=$ \texttt{\seqsplit{8052052864494282026936554828108270653132497331415342654524953650923052693794334960071212172496734866484799037564}}\par\hspace*{2em}$q=$ \texttt{\seqsplit{3804268552247835960132490150042011916938161456300736579073919775994015047884440754189937130724900872134584417691005673367716372013092041015625}}\end{minipage}\par\smallskip
\noindent\begin{minipage}{\linewidth}\small\raggedright \textbf{$n=42$}\quad $p=$ \texttt{\seqsplit{2015048289906411838395766156442835993236769435520891411061025582163646769166333934652907972158693965520748765428752135344}}\par\hspace*{2em}$q=$ \texttt{\seqsplit{5575366529031768503317333462127839044043729419952288613979821975940406800779128356927376468040926577491097687505051869040004949896596372127532958984375}}\end{minipage}\par\smallskip
\noindent\begin{minipage}{\linewidth}\small\raggedright \textbf{$n=43$}\quad $p=$ \texttt{\seqsplit{3272339283444339744744748468982565005064837786877038257782524850456443234516060294994544850595741327337168385630154124}}\par\hspace*{2em}$q=$ \texttt{\seqsplit{53098728847921604793498413925027038514702184951926558228379256913718160007420270065975013981342157880867597023857636848000047141872346401214599609375}}\end{minipage}\par\smallskip
\noindent\begin{minipage}{\linewidth}\small\raggedright \textbf{$n=44$}\quad $p=$ \texttt{\seqsplit{231748165705291525376774477660894273129543941905582346191352954440660995052239355702595900526640257713877267173554969083207168}}\par\hspace*{2em}$q=$ \texttt{\seqsplit{22083720176335738294372275390147953422309789827312917824100305956491274615512084569729707184204367922480475929834697675414662406268173917196691036224365234375}}\end{minipage}\par\smallskip
\noindent\begin{minipage}{\linewidth}\small\raggedright \textbf{$n=45$}\quad $p=$ \texttt{\seqsplit{176952191553009133529815447727919232239361529685589535265995955902836321052220538521311124514768576702797651544004319469566626728808}}\par\hspace*{2em}$q=$ \texttt{\seqsplit{99154733154578119147601914771168633024639573905774153445565696428430128986094637577604189582596849140437445459733511323635037227036568674995531328022480010986328125}}\end{minipage}\par\smallskip
\twocolumngrid
\subsection{Logarithmic susceptibility}\label{app:log_coefficients}
The logarithmic coefficients are obtained by exact rational arithmetic from $\chi'=\chi F'$:
\begin{equation}
 b_n=A_n-\frac1n\sum_{k=1}^{n-1}k\,b_kA_{n-k}.
 \label{eq:logrecurrence}
\end{equation}
\subsection{Rational estimator sequences}
The data file \texttt{exact\_sequences.csv} lists $A_n,b_n,u_n,\rho_n,v_n,\sigma_n,d_n,e_n$ as exact fractions, where $e_n=\sigma_n-\sigma_{n-1}$ (Appendix~\ref{app:rational_series}). The script \texttt{analysis.py} reproduces these sequences and checks their identities.
\section{Mathematical Structure of the Coupled Critical Estimators}\label{app:curvature_math}
\subsection{Finite-difference identities}\label{app:curvature}
We next derive the common curvature representation
introduced in Sec.~\ref{sec:critical}. Its curvature $d_n$ comes from
the logarithmic coefficients $b_n$, not from the susceptibility-coefficient
curvature $K_n$ of Appendix~\ref{app:A_curvature}. From
$b_1=1/3$, $b_2=1/30$, and $b_3=4/945$, we obtain
\begin{equation}
 \begin{aligned}
 u_2&=\frac15,&u_3&=\frac8{21},\\
 \rho_3&=u_3-u_2=\frac{19}{105},&
 v_3&=u_3-3\rho_3=-\frac{17}{105}.
 \end{aligned}
 \label{eq:app_curvature_initial_values}
\end{equation}
By the definitions $\rho_n=u_n-u_{n-1}$ and
$v_n=u_n-n\rho_n$, direct subtraction yields the exact
identities
\begin{equation}
 \begin{aligned}
 \rho_n-\rho_{n-1}&=d_n,\\
 v_n-v_{n-1}&=-(n-1)d_n.
 \end{aligned}
 \label{eq:app_curvature_finite_differences}
\end{equation}
\subsection{Generating-function and endpoint representations}\label{app:endpoint_repr}
In generating-function language, writing
$U(z)=\sum_{n\ge2}u_nz^{n-2}$ and using
$u_2=1/5$, $u_3=8/21$ yields the exact formal-series identity
\begin{equation}
 z^2D(z)=(1-z)^2U(z)-\frac15+\frac{2z}{105}.
 \label{eq:curvature_formal_identity}
\end{equation}
It makes explicit the removal of the affine component of $u_n$
by the second difference; no convergence at $z=1$ is asserted.

Summing from $n=4$ to $N$ therefore gives
\begin{equation}
 \begin{aligned}
 \rho_N&=\frac{19}{105}+\sum_{n=4}^{N}d_n,\\
 v_N&=-\frac{17}{105}-\sum_{n=4}^{N}(n-1)d_n.
 \end{aligned}
 \label{eq:curvature_finite_sums}
\end{equation}
If both limits exist, then the corresponding ordinary and weighted
series converge, and for $D(z)=\sum_{n\ge4}d_nz^{n-4}$,
\begin{equation}
 \begin{aligned}
 D(1)&=\sum_{n=4}^{\infty}d_n,\\
 3D(1)+D'(1)&=\sum_{n=4}^{\infty}(n-1)d_n.
 \end{aligned}
 \label{eq:app_curvature_endpoint_sums}
\end{equation}
Here $D(1)$ and $D'(1)$ denote the one-sided limits as $z\uparrow1$,
when the corresponding series converge; no analytic continuation through
$z=1$ is assumed.
A sufficient coefficient regularity condition is
$u_n=\lambda n+\lambda(\sigma-1)+\varepsilon_n$ with
$\varepsilon_n\to0$ and
$n(\varepsilon_n-\varepsilon_{n-1})\to0$.
It implies $\rho_n\to\lambda$ and
$v_n\to\lambda(\sigma-1)$. Identifying $\lambda=x_c^{-1}$
and $\sigma$ with the physical singularity exponent is an additional
assumption; the leading behavior of $F$ alone need not ensure this
ratio regularity. Under these conditions,
Eqs.~\eqref{eq:curvature_finite_sums} and
\eqref{eq:app_curvature_endpoint_sums} prove
Eq.~\eqref{eq:curvature_tc_endpoint}. At finite order the same calculation yields
\begin{equation}
\begin{aligned}
 T_N/J&=\pi^2[19/105+D_N(1)],\\
 \sigma_N&=1-\frac{17/105+3D_N(1)+D_N'(1)}{19/105+D_N(1)}.
\end{aligned}\label{eq:curvature_finite_endpoint}
\end{equation}
\subsection{Rational telescoping series}\label{app:rational_series}
Equivalently, the two rational series take the form
\begin{equation}
 \begin{aligned}
 \frac{T_c}{J}&=\pi^2\left[\frac{19}{105}+
 \sum_{n=4}^{\infty}d_n\right],\\
 \sigma&=1+\frac{-\frac{17}{105}-\sum_{n=4}^{\infty}(n-1)d_n}
 {\frac{19}{105}+\sum_{n=4}^{\infty}d_n}.
 \end{aligned}
 \label{eq:curvature_joint_rational_series}
\end{equation}
The increments follow from the exact $A_n$ via Eq.~\eqref{eq:logrecurrence} and are listed in \texttt{exact\_sequences.csv}.

There is also a single telescoping rational series for the exponent.
For $\sigma_N=1+v_N/\rho_N$, direct subtraction yields
\begin{equation}
 \sigma_N-\sigma_{N-1}=e_N,
 \qquad e_N=-\frac{u_{N-1}}{\rho_N\rho_{N-1}}d_N.
 \label{eq:app_curvature_exponent_increment}
\end{equation}
Since $\sigma_3=2/19$, the same limiting assumptions give
\begin{equation}
 \sigma=\frac{2}{19}+\sum_{n=4}^{\infty}e_n,
 \label{eq:app_curvature_single_sigma_series}
\end{equation}
provided the denominators remain nonzero.
Both critical parameters therefore possess rational telescoping
representations, while Eq.~\eqref{eq:curvature_tc_endpoint} expresses their shared dependence
on $D(z)$.

\subsection{Conditional critical-temperature enclosure}
\label{app:curvature_enclosure}
The known finite-order reversal cautions against extrapolating short trends as asymptotic laws; it does not establish the sign of the unknown curvature tail. Assuming the limits in Sec.~\ref{sec:critical}, with $v=\lim_{n\to\infty}v_n=\lambda(\sigma-1)$, we have $(T_c-T_N)/J=\pi^2(\lambda-\rho_N)$ and $\sigma-\sigma_N=v/\lambda-v_N/\rho_N$. The tails of $\rho_N$ and $v_N$ are governed by the same curvature coefficients, yielding a conditional bound.

\begin{proposition}[Nonnegative curvature tail]
\label{prop:positive_curvature_bound}
Let $N\ge3$ with $\rho_N>0$. Assume that $\rho_n\to\lambda>0$
and $v_n\to v$, that these limits identify
$T_c/J=\pi^2\lambda$ and $\sigma=1+v/\lambda$ with
$0<\sigma<1$, and that $d_n\ge0$ for every $n>N$.
Then
\begin{equation}
 \rho_N\le\lambda\le\rho_N
 \left(1+\frac{\sigma_N-\sigma}{N+\sigma-1}\right),
 \label{eq:app_enclosure_proposition}
\end{equation}
where $\sigma_N=1+v_N/\rho_N$. In particular,
$\sigma_N\ge\sigma$, and the lower inequality is strict if
$\sigma_N>\sigma$.
\end{proposition}

\begin{proof}
The finite-difference identities
\eqref{eq:app_curvature_finite_differences} give
\begin{equation}
 \begin{aligned}
 \lambda-\rho_N&=\sum_{n=N+1}^{\infty}d_n,\\
 v_N-v&=\sum_{n=N+1}^{\infty}(n-1)d_n.
 \end{aligned}
 \label{eq:app_enclosure_tails}
\end{equation}
Both ordinary sums converge by the assumed limits. Since
$v=(\sigma-1)\lambda$ and
$v_N=(\sigma_N-1)\rho_N$, eliminating $v$ and
$\lambda$ gives the \emph{exact weighted-tail identity}
\begin{equation}
 \sum_{n=N+1}^{\infty}(n+\sigma-2)d_n
 =\rho_N(\sigma_N-\sigma).
 \label{eq:app_enclosure_weighted_identity}
\end{equation}
For $n\ge N+1$ and $0<\sigma<1$ the weights obey
$n+\sigma-2\ge N+\sigma-1>0$. Positivity therefore yields
\begin{equation}
 \begin{aligned}
 0\le(N+\sigma-1)(\lambda-\rho_N)
 &\le\sum_{n>N}(n+\sigma-2)d_n\\
 &=\rho_N(\sigma_N-\sigma).
 \end{aligned}
 \label{eq:app_enclosure_inequality}
\end{equation}
Dividing by $N+\sigma-1$ proves the claim. When the
right-hand side is positive, at least one $d_n$ is positive,
so $\lambda>\rho_N$.
\end{proof}

For $N=45$ and the KT hypothesis $\sigma=1/2$, the weighted tail in Eq.~\eqref{eq:app_enclosure_weighted_identity} is $\rho_{45}(\sigma_{45}-1/2)=0.000460163834659080870376\ldots$. The conditional temperature interval following Eq.~\eqref{eq:conditional_general_bound} has endpoints $1.5252492223854\ldots$ and $1.525351281599062\ldots$, with width $1.020592136578296\ldots\times10^{-4}$.

The bound is optimal \emph{given only} nonnegativity and the
weighted-tail identity: the upper endpoint is attained by an
abstract nonnegative tail supported at $n=N+1$, while the lower
endpoint is an infimum approached by shifting the same weighted
mass arbitrarily far out. Such tails need not be realizable as
susceptibility coefficients of the Ising chain. If positivity
continues beyond order 45, the lower bounds increase with $N$
and the upper bounds decrease, producing nested conditional
intervals.

\subsection{Asymptotic curvature and endpoint branches}\label{app:endpoint_branches}
A possible origin of eventual positive curvature is a power correction. Suppose
$u_n=\lambda n+v+cn^{-\delta}+o(n^{-\delta})$ with $\delta>0$,
and suppose the remainder has sufficiently regular first and second
finite differences to preserve the displayed leading terms. Then
\begin{equation}
 \begin{aligned}
 d_n&\sim c\delta(\delta+1)n^{-\delta-2},\\
 \rho_n-\lambda&\sim-c\delta n^{-\delta-1},\\
 \sigma_n-\sigma&\sim\frac{c(1+\delta)}{\lambda}n^{-\delta}.
 \end{aligned}
 \label{eq:conditional_curvature_asymptotics}
\end{equation}
If $c>0$, these relations imply eventual positive curvature and an
approach of $T_n$ from below and $\sigma_n$ from above. Neither the
sign of $c$ nor the onset of this regime at $n=46$ has been
established. Consequently this mechanism motivates, but does not
prove, the sign hypothesis used in Proposition~\ref{prop:positive_curvature_bound}.

For the integer-power case of the ratio $r_n=b_n/b_{n-1}$, suppose $r_n=\lambda+v/n+c/n^2+c_3/n^3+\mathcal O(n^{-4})$ with regular finite differences of the remainder, $\sum_{n>N}d_n=c/[N(N-1)]+\mathcal O(N^{-3})$. Neither this expansion nor its remainder is established for the inverse-square chain; noninteger and logarithmic corrections can change the powers.

Under the conditional power correction $u_n=\lambda n+v+cn^{-\delta}+o(n^{-\delta})$ and the difference regularity in Eq.~\eqref{eq:conditional_curvature_asymptotics}, coefficient transfer suggests a nonanalytic contribution
\begin{equation}
 D(z)_{\rm nonan}\sim c\Gamma(1-\delta)(1-z)^{1+\delta}
\end{equation}
for nonintegral $\delta>0$, after subtraction of regular Taylor terms and with suitable analytic and dominance conditions. Indeed $[z^m](1-z)^\alpha\sim m^{-\alpha-1}/\Gamma(-\alpha)$ for nonintegral $\alpha$, and $\delta(\delta+1)\Gamma(-1-\delta)=\Gamma(1-\delta)$. For $\delta=1/2$ this gives $c\sqrt\pi(1-z)^{3/2}$; for $\delta=1$ the corresponding logarithmic term is $-c(1-z)^2\log(1-z)$. In both cases the first derivative can be finite despite a singular second derivative.

For example, if the observable itself has the sharper asymptotic $F(x)=Ct^{-\sigma}+B_\ell\log t+\cdots$, $t=1-\lambda x$, and $0<\sigma<1$, the logarithmic term gives coefficients $-B_\ell\lambda^n/n$. If this is the leading relative correction and the remainder is sufficiently regular, the ratio correction is $c n^{-\sigma}$ with $c=\lambda\sigma B_\ell\Gamma(\sigma)/C$. The corresponding branch contribution is
\begin{equation}
 D(z)_{\rm nonan}\sim\frac{\lambda\pi\sigma B_\ell}{C\sin(\pi\sigma)}(1-z)^{1+\sigma}.
\end{equation}
This relation is conditional on a nonzero logarithmic prefactor and appropriate transfer assumptions. It is not a second independent measurement of $\sigma$, and the finite series does not establish that this correction dominates. A vanishing $B_\ell$ or other correction structure changes the endpoint branch. Consequently analytic rational approximants at $z=1$ need not capture all the relevant subleading behavior.

\subsection{Ordinary convergence and Abel endpoints}\label{app:endpoint_convergence}
The finite identities establish ordinary convergence of $\sum d_n$ and $\sum (n-1)d_n$ if the stated limits of $\rho_n$ and $v_n$ exist. Abel's theorem then identifies the corresponding radial limits of $D$ and $D'$. The reverse inference is not automatic: $D(z)=1/(1+z)$ has finite radial endpoint values $D(1^-)$ and $D'(1^-)$ but neither Taylor sum at $1$ converges. Our Pad\'e evaluations are estimates of endpoints, not proofs of ordinary convergence.
\section{Numerical Continuation and Critical-Parameter Evaluation}\label{app:extrapolation}
The continuation methods below use the same finite susceptibility series. Variation among approximants measures sensitivity to the continuation, not statistical uncertainty.
\subsection{Direct curvature Pad\'e continuation}\label{app:curvature_pade}
For every input order $N=28,\ldots,45$, we use all full-order Pad\'e approximants $P_L/Q_M$ to $D_N$ with $M=2,\ldots,\lfloor(N-4)/2\rfloor$, $L=N-4-M$, and $Q_M(0)=1$. Coefficient matching uses rational inputs converted to 100-digit arithmetic, and endpoint values are recomputed at 160 digits. Define $R=P_L(1)/Q_M(1)$ and $R'=[P_L'(1)-RQ_M'(1)]/Q_M(1)$. Equation~\eqref{eq:curvature_tc_endpoint} then gives the pair by substitution of $R,R'$. The following numerical screening is applied without reference to the resulting temperature or exponent:
\begin{enumerate}[label=(\roman*),leftmargin=*]
\item The minimum distance of a denominator root from the real segment $[0,1]$ must exceed $0.02$.
\item The minimum distance of a denominator root from $z=1$ must exceed $0.05$.
\item The minimum relative pole-zero separation $|q-p|/\max(1,|q|)$, over denominator roots $q$ and numerator roots $p$, must exceed $10^{-5}$.
\item Absolute differences between endpoint estimates at 100 and 160 digits must be below $10^{-10}$ in $T_c/J$ and $10^{-8}$ in $\sigma$.
\end{enumerate}
Root distances are computed numerically from double-precision companion-matrix eigenvalues, rather than by exact root isolation. The distance criteria also exclude removable and nearly removable defects. Neither the sign of the curvature tail nor the inferred exponent enters the selection. The complete degree scan is tabulated in \texttt{curvature\_pade\_grid.csv} and can be reproduced with \texttt{analysis.py}. Of the 270 approximants, 152 satisfy the criteria. At $N=45$, 11 of 19 satisfy the criteria; Table~\ref{tab:curvature_screen} shows every degree, including rejected approximants. In particular the $[37/4]$ and $[21/20]$ endpoint estimates have a real-axis defect and are excluded from the medians in Table~\ref{tab:estimators}.
\begin{table*}[!htbp]
\caption{Full-order curvature Pad\'e diagnostics at $N=45$. The distance $d_{\rm seg}$ is to $[0,1]$, $d_1$ to $z=1$, and $d_{\rm pz}$ is the minimum relative pole-zero separation. Values are rounded for display; acceptance uses unrounded numerical diagnostics. All pairs pass the precision test.}\label{tab:curvature_screen}
\begin{ruledtabular}\begin{tabular}{rrrrrrc}
$[L/M]$ & $T_c/J$ & $\sigma_{\rm eff}$ & $d_{\rm seg}$ & $d_1$ & $d_{\rm pz}$ & Pass\\\hline
{[39/2]} & 1.525349551 & 0.4994738 & 0.134 & 0.134 & 3.37e-03 & yes \\
{[38/3]} & 1.525337129 & 0.5000966 & 0.109 & 0.109 & 6.05e-04 & yes \\
{[37/4]} & 1.525337762 & 0.5000634 & 0 & 0.11 & 1.17e-15 & no \\
{[36/5]} & 1.525312828 & 0.5021008 & 0.0233 & 0.0233 & 1.40e-05 & no \\
{[35/6]} & 1.525331181 & 0.5004341 & 0.0902 & 0.0902 & 2.28e-04 & yes \\
{[34/7]} & 1.525330628 & 0.5004727 & 0.0878 & 0.0878 & 2.48e-04 & yes \\
{[33/8]} & 1.525332566 & 0.5003408 & 0.0999 & 0.0999 & 2.38e-04 & yes \\
{[32/9]} & 1.525330111 & 0.5005107 & 0.0864 & 0.0864 & 2.98e-04 & yes \\
{[31/10]} & 1.525330912 & 0.5004540 & 0 & 0.0892 & 2.31e-14 & no \\
{[30/11]} & 1.525330255 & 0.5005002 & 0.0868 & 0.0868 & 2.86e-04 & yes \\
{[29/12]} & 1.525330254 & 0.5005003 & 0.0868 & 0.0868 & 2.86e-04 & yes \\
{[28/13]} & 1.525330263 & 0.5004996 & 0.0868 & 0.0868 & 2.86e-04 & yes \\
{[27/14]} & 1.525330218 & 0.5005029 & 0.0867 & 0.0867 & 2.89e-04 & yes \\
{[26/15]} & 1.525330200 & 0.5005042 & 0.0866 & 0.0866 & 3.52e-15 & no \\
{[25/16]} & 1.525330210 & 0.5005035 & 0.0867 & 0.0867 & 1.20e-05 & yes \\
{[24/17]} & 1.525330207 & 0.5005037 & 0.0867 & 0.0867 & 1.30e-15 & no \\
{[23/18]} & 1.525330202 & 0.5005041 & 0.0866 & 0.0866 & 1.55e-15 & no \\
{[22/19]} & 1.525330209 & 0.5005035 & 0.0867 & 0.0867 & 1.85e-15 & no \\
{[21/20]} & 1.525330086 & 0.5005121 & 0 & 0.0863 & 1.60e-11 & no \\
\end{tabular}\end{ruledtabular}
\end{table*}
Relaxing the three root-distance thresholds to $(0.01,0.025,10^{-6})$ leaves the order-45 accepted set unchanged. Tightening them to $(0.04,0.075,10^{-4})$ leaves 10 approximants with marginal medians $1.52533045$ and $0.500486$, respectively. The ranges of the accepted temperatures and exponents are unchanged at the reported precision. The low-order estimates may be sensitive to the chosen degree range, and analytic continuation of a finite prefix is nonunique.
\begin{table}[!htbp]
\caption{Number of accepted curvature approximants and marginal medians at the last five input orders. These are descriptive summaries, not uncertainty estimates.}\label{tab:curvature_order_scan}
\begin{ruledtabular}\begin{tabular}{rccc}
$N$ & Pass / total & Median $T_c/J$ & Median $\sigma$\\\hline
41 & 9/17 & 1.525332359 & 0.5003593 \\
42 & 9/18 & 1.525331162 & 0.5004377 \\
43 & 13/18 & 1.525330485 & 0.5004841 \\
44 & 15/19 & 1.525330197 & 0.5005045 \\
45 & 11/19 & 1.525330263 & 0.5004996 \\
\end{tabular}\end{ruledtabular}
\end{table}
\subsection{Logarithmic-derivative Pad\'e estimators}\label{app:derivative_pade}
To estimate the critical singularity using simple-pole approximants, we apply Pad\'e analysis to logarithmic derivatives of $F=\log\chi$.  For a series known through $b_N$, put $\widetilde F(y)=F(y/a)$, $a=0.154534$, and define
\begin{equation}
 \begin{aligned}
 G(y)&=\frac{\widetilde F(y)}{y},\qquad H_0(y)=\frac{G'(y)}{G(y)},\\
 H_k(y)&=\frac{\widetilde F^{(k+1)}(y)}{\widetilde F^{(k)}(y)},\qquad k=1,2.
 \end{aligned}
 \label{eq:app_h_definitions}
\end{equation}
The required input series follow directly from the exact $b_n$; explicitly,
\begin{equation}
 \widetilde F^{(k)}(y)=
 \sum_{m=0}^{N-k}\frac{(m+k)!}{m!}
 \frac{b_{m+k}}{a^{m+k}}y^m,
 \qquad k\geq1.
 \label{eq:app_fk_series}
\end{equation}
A Pad\'e approximant $P_L(y)/Q_M(y)$, $Q_M(0)=1$, matches the available Taylor series through degree $L+M$.  For $H_0$ and $H_1$ the highest available degree is $N-2$; for $H_2$ it is $N-3$.  At a selected simple zero $Q_M(y_*)=0$, the effective exponent reads
\begin{equation}
 \begin{aligned}
 \sigma_{\mathrm{eff}}(H_0)&=-\frac{P_L(y_*)}{Q_M'(y_*)},\\
 \sigma_{\mathrm{eff}}(H_k)&=-\frac{P_L(y_*)}{Q_M'(y_*)}-k\quad(k=1,2),\\
 \frac{T_c}{J}&=\frac{\pi^2a}{y_*}.
 \end{aligned}
 \label{eq:residue_formula}
\end{equation}
The $H_0$ method is the standard Dlog--Pad\'e procedure. The derivative transforms $H_1,H_2$ require no additional microscopic observables.  They also amplify high-order coefficients and may introduce poles associated with zeros of $\widetilde F^{(k)}$; proximity between their selected poles is therefore not a uniqueness theorem.

\begin{table*}[!htbp]
\caption{Near-balanced logarithmic-derivative Pad\'e estimates at successive maximum input orders $N$. Each pair gives $T_c/J$ and $\sigma_{\rm eff}$ for the indicated transform. The variation of the earlier-order estimates illustrates the sensitivity to truncation order.}\label{tab:app_derivative_scan}
\begin{ruledtabular}
\begin{tabular}{rcccccc}
 & \multicolumn{2}{c}{$H_0$} & \multicolumn{2}{c}{$H_1$} & \multicolumn{2}{c}{$H_2$}\\
$N$ & $T_c/J$ & $\sigma_{\rm eff}$ & $T_c/J$ & $\sigma_{\rm eff}$ & $T_c/J$ & $\sigma_{\rm eff}$\\\hline
28 & 1.5249648 & 0.534658 & 1.5252799 & 0.504740 & 1.5266472 & 0.464491\\
29 & 1.5249368 & 0.535553 & 1.5252514 & 0.506782 & 1.5268904 & 0.478775\\
30 & 1.5249149 & 0.536213 & 1.5252662 & 0.505709 & 1.5245420 & 0.617847\\
31 & 1.5249649 & 0.534677 & 1.5255624 & 0.484589 & 1.5254461 & 0.490076\\
32 & 1.5250965 & 0.529960 & 1.5253337 & 0.500885 & 1.5253994 & 0.494373\\
33 & 1.5250720 & 0.530918 & 1.5253307 & 0.501098 & 1.5255945 & 0.478992\\
34 & 1.5250809 & 0.530572 & 1.5253171 & 0.502160 & 1.5253243 & 0.501935\\
35 & 1.5250916 & 0.530145 & 1.5253264 & 0.501417 & 1.5253248 & 0.501882\\
36 & 1.5250933 & 0.530075 & 1.5253250 & 0.501525 & 1.5253243 & 0.501930\\
37 & 1.5250909 & 0.530176 & 1.5253512 & 0.500155 & 1.5252936 & 0.505653\\
38 & 1.5250498 & 0.531580 & 1.5253140 & 0.502503 & 1.5252902 & 0.506121\\
39 & 1.5250398 & 0.531850 & 1.5253139 & 0.502514 & 1.5252927 & 0.505782\\
40 & 1.5250653 & 0.531121 & 1.5253140 & 0.502504 & 1.5253042 & 0.504239\\
41 & 1.5250868 & 0.530381 & 1.5253228 & 0.501658 & 1.5253067 & 0.503908\\
42 & 1.5250508 & 0.531545 & 1.5253205 & 0.501870 & 1.5253241 & 0.501425\\
43 & 1.5252507 & 0.520931 & 1.5253204 & 0.501883 & 1.5253178 & 0.502359\\
44 & 1.5252301 & 0.522488 & 1.5253205 & 0.501872 & 1.5253211 & 0.501876\\
45 & 1.5252343 & 0.522182 & 1.5253215 & 0.501776 & 1.5253455 & 0.497672\\
\end{tabular}
\end{ruledtabular}
\end{table*}

The near-balanced $H_1$ estimate exhibits finite-order excursions at $N=31$ and $37$ before returning near $T_c/J=1.52532$ at subsequent orders; convergence is therefore not monotone. For $H_0$ and $H_1$ we use $L=\lfloor(N-2)/2\rfloor$, $M=N-2-L$, and for $H_2$ we use $L=\lfloor(N-3)/2\rfloor$, $M=N-3-L$. The representative degrees at $N=45$ are $[21/22]$, $[21/22]$, and $[21/21]$, respectively. The $H_k$ rational systems were solved with 100-digit working precision and roots were refined near the positive real axis. We report the pole nearest $y=1$ among the numerically identified real positive roots in the selection neighborhood $0.90<y<1.10$. The selected poles are local candidates for the physical singularity; additional poles may occur outside this neighborhood.

\subsection{Inhomogeneous differential approximants}\label{app:da}
To estimate the critical singularity beyond rational Pad\'e approximants, we fit inhomogeneous differential equations to the same truncated series \cite{FisherAuYang1979,HunterBaker1979}, an established approach in lattice-series analysis \cite{Guttmann1987}.  The first-order family (DA1) determines the polynomials $Q,P,R$ from the truncated $G$ series by matching
\begin{equation}
 Q(y)G'(y)+P(y)G(y)=R(y),\qquad Q(0)=1.
 \label{eq:app_da1}
\end{equation}
At a simple zero $y_*$ of $Q$ the homogeneous indicial exponent is $\sigma_{\rm DA1}=P(y_*)/Q'(y_*)$.  The representative order-45 degrees $(\deg Q,\deg P,\deg R)=(18,18,6)$ give $T_c/J\simeq1.5253696228$ and $\sigma_{\rm DA1}\simeq0.4932066828$.

For the second-order family (DA2), with $\mathcal{D}=y\partial_y$, the defining equation is
\begin{equation}
 Q_2(y)\mathcal{D}^2G+Q_1(y)\mathcal{D}G+Q_0(y)G=R(y),\quad Q_2(0)=1.
 \label{eq:app_da2}
\end{equation}
At a simple zero of $Q_2$, the nontrivial Frobenius exponent is
\begin{equation}
 \sigma_{\rm DA2}=\frac{Q_1(y_*)}{y_*Q'_2(y_*)}-1.
 \label{eq:app_da2_exponent}
\end{equation}
For the representative DA1 and DA2 sequences, we retain the respective inhomogeneous degrees 6 and 2 and extend the near-balanced degree choices without optimizing agreement with the KT exponent. Explicitly, the DA1 degrees are $(\lfloor(N-9)/2\rfloor,\lceil(N-9)/2\rceil,6)$, while the DA2 degrees are
\begin{equation*}
\begin{aligned}
(&\lfloor(N-7)/3\rfloor,\ \lfloor(N-6)/3\rfloor,\\
 &\lfloor(N+1)/3\rfloor,\ 2).
\end{aligned}
\end{equation*}
The degrees $(12,13,15,2)$ at order 45 yield $T_c/J\simeq1.5255574811$ and $\sigma_{\rm DA2}\simeq0.3742662738$.

The Dlog--Pad\'e grid uses total degrees $S=L+M=N-4,N-2$, with $L=\lfloor S/2\rfloor+j$, $M=S-L$, and $j=-2,\ldots,2$. DA1 varies $r=\deg R=3,6,9,12$, sets $S=N-3-r$, and uses $(\deg Q,\deg P)=(\lfloor S/2\rfloor+j,S-\lfloor S/2\rfloor-j)$ with the same five $j$. DA2 varies $r=0,2,4,6$; writing $S=N-3-r$, $a_0=\lfloor S/3\rfloor$, and $z=S-2a_0$, the three splits $(\deg Q_2,\deg Q_1,\deg Q_0)$ are $(a_0-1,a_0,z+1)$, $(a_0,a_0,z)$, and $(a_0+1,a_0,z-1)$. The matching systems use 100-digit arithmetic. The preliminary double-precision root screen requires $|\Im y_*|<5\times10^{-5}$, followed by high-precision real-root refinement. The adopted filter retains refined roots in $0.94<y_*<1.06$ with $0.1<\sigma_{\rm eff}<1$, selecting the root nearest $y=1$ for each approximant. These filters deliberately select the branch near $y=1$ and are \emph{not} evidence that this branch is globally dominant.

\begin{\degreegridtable}[!htbp]
\caption{Accepted degree-grid median $T_c/J$ values. The degree grids follow the matching rules in the text. The scatter is descriptive, not a statistical error.}\label{tab:app_archived_medians}
\begin{ruledtabular}
\begin{tabular}{rccc}
$N$ & Dlog--Pad\'e & DA1 & DA2\\
\hline
28 & 1.524961382 & 1.525301697 & 1.524693609\\
30 & 1.524957795 & 1.525032706 & 1.525112257\\
32 & 1.524957919 & 1.525026277 & 1.525417902\\
33 & 1.525028951 & 1.525252075 & 1.525419904\\
34 & 1.525083083 & 1.525263591 & 1.525332139\\
35 & 1.525088602 & 1.525285201 & 1.525303959\\
36 & 1.525087674 & 1.525283097 & 1.525310840\\
37 & 1.525089890 & 1.525284211 & 1.525303624\\
38 & 1.525086233 & 1.525285091 & 1.525324577\\
39 & 1.525043535 & 1.525287602 & 1.525344714\\
40 & 1.525029983 & 1.525287326 & 1.525335152\\
41 & 1.525040711 & 1.525452048 & 1.525339532\\
42 & 1.525058055 & 1.525351531 & 1.525359795\\
43 & 1.525211381 & 1.525398790 & 1.525413646\\
44 & 1.525226564 & 1.525389734 & 1.525374430\\
45 & 1.525234308 & 1.525351881 & 1.525382958\\
\end{tabular}
\end{ruledtabular}
\end{\degreegridtable}

\begin{figure}[!htbp]
\centering\includegraphics[width=\columnwidth]{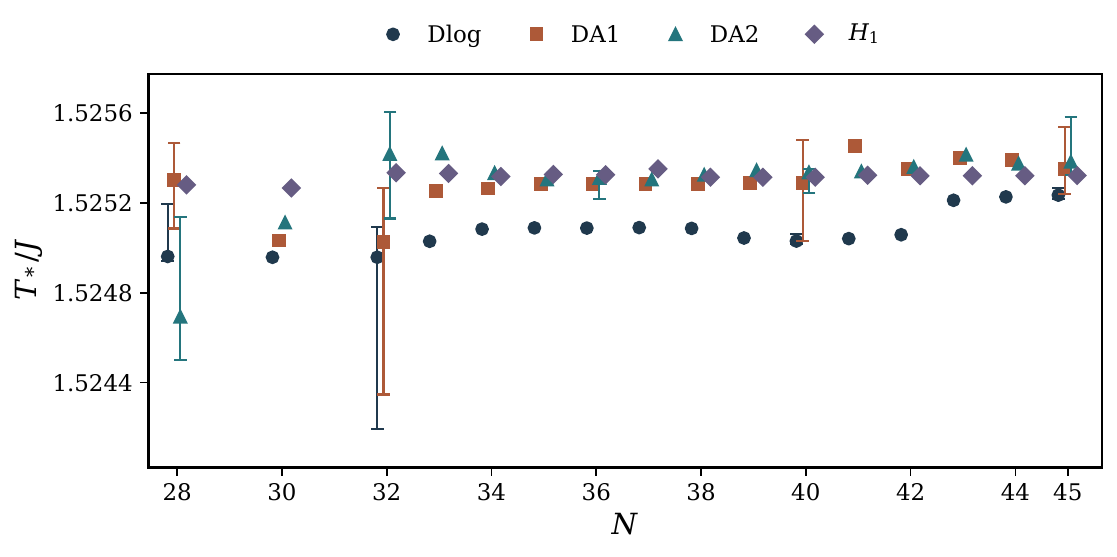}
\caption{Critical-temperature estimates from truncated series. Dlog--Pad\'e and DA1/DA2 show accepted-grid medians; whiskers at selected orders represent 15--85\% descriptive spreads. $H_1$ is a near-balanced estimate.}\label{fig:critical_convergence}
\end{figure}

The 15--85\% intervals shown as whiskers in Fig.~\ref{fig:critical_convergence} are obtained from the degree scans at $N=28,32,36,40,45$.  At the other plotted orders only the accepted-grid medians are displayed; the missing whiskers must not be interpreted as zero spread.  The horizontal offsets separate overlapping estimator markers at the same integer order.  All intervals describe variation among selected approximants, not sampling uncertainty.

At order 45, the denominator-root scan detects several positive-real candidates. Table~\ref{tab:app_root_screen} counts approximants with multiple denominator zeros before imposing the local-exponent acceptance filter. The pole selected near $y=1$ is not proved globally dominant by this procedure; nor are the near-balanced derivative-Pad\'e poles independent evidence, since all use the same coefficient sequence.
\begin{table}[!tbp]
\caption{Denominator-root diagnostics at $N=45$. ``Multiple'' counts approximants with at least two nearly real positive roots in $0.94<y<1.06$, before the exponent filter. The last column counts approximants with a root in $0.98<y<0.995$; such roots need not satisfy the accepted-exponent criterion.}\label{tab:app_root_screen}
\begin{ruledtabular}
\begin{tabular}{lrrr}
Family & Scanned & Multiple & $0.98<y<0.995$\\
\hline
Dlog--Pad\'e & 10 & 10 & 0\\
DA1 & 20 & 16 & 1\\
DA2 & 12 & 7 & 2\\
\end{tabular}
\end{ruledtabular}
\end{table}
The central value $T_c/J=1.544$ of Ref.~\cite{TowerEtAl2026} corresponds to $y\simeq0.988$. One DA1 denominator, with degrees $(13,17,12)$, has a real zero at $y\simeq0.9926181$ in the test window, corresponding to $T/J\simeq1.536532$ with local exponent $\sigma_{\rm DA1}\simeq0.29310$. It passes the exponent filter, but another accepted root of the same approximant lies closer to $y=1$ and is selected by the protocol. The two DA2 roots in the test window give local exponents above 11 and fail the filter. These numerical diagnostics do not establish a unique physical singularity or rigorously exclude the higher-temperature region.

\subsection{Direct asymptotics of the susceptibility coefficients}\label{app:saddle}
To check the critical-temperature estimate directly against the original susceptibility coefficients $A_n$, we use their KT-motivated saddle-point form.  Under the additional analytic and dominance conditions needed for a saddle-point transfer of $\log\chi\sim C(1-\lambda x)^{-1/2}$, the coefficients admit the leading structure
\begin{equation}
 \log A_n=\alpha+n\log\lambda+B n^{1/3}
 -\frac56\log n+\cdots.
 \label{eq:coefficient_saddle}
\end{equation}
The $n^{-5/6}$ prefactor and $n^{1/3}$ stretching are the fixed theoretical assumptions of this fit; they have not been established from the finite coefficient prefix alone. Fitting $\alpha,\log\lambda,B$ to $A_n$ on $35\le n\le45$ gives $T_c/J\simeq1.5252869074$ and $B\simeq4.30935$. As an out-of-sample test, a fit on $30\le n\le40$ predicts $A_{41},\ldots,A_{45}$ with relative RMS error $7.28\times10^{-6}$. This error measures prediction accuracy on the five withheld orders.

For comparison, we fit $\log A_n=\alpha+n\log\lambda+Bn^q-(1-q/2)\log n$ with three free parameters $\alpha,\log\lambda,B$ and fixed stretching power $q$. Fits using $q=1/4$, $2/5$, and $1/2$ on $30\le n\le40$ give respective withheld relative RMS errors $3.78\times10^{-4}$, $3.10\times10^{-4}$, and $7.54\times10^{-4}$ on $n=41,\ldots,45$, compared with $7.28\times10^{-6}$ for $q=1/3$. This favors the KT-motivated stretching power among the specified forms and orders, but does not uniquely determine the asymptotic exponent. Fitted logarithmic prefactors or additional inverse-power corrections can change the inferred $\lambda$ with little change in near-term coefficient predictions.

Under the singularity and transfer assumptions of Eq.~\eqref{eq:essential_form}, the leading saddle for $A_n=[x^n]\exp F(x)$ occurs at $t_*=(\sigma C/n)^{1/(1+\sigma)}$, with $t=1-\lambda x$. Evaluating $Ct^{-\sigma}+nt$ gives
\begin{equation}
 B=(1+\sigma)\left(\frac{C}{\sigma^\sigma}\right)^{1/(1+\sigma)},
 \quad \sigma=\tfrac12:\quad B=\tfrac32(2C^2)^{1/3}.
 \label{eq:amplitude_consistency}
\end{equation}
At fixed $T/J=1.5253$ and $\sigma=1/2$, the mean of $C_n=b_n n!/[\lambda^n(1/2)_n]$ over $35\le n\le45$ is $3.46171$, giving $B\simeq4.32476$. Fitting $\log A_n-n\log\lambda+(5/6)\log n$ to a constant plus $Bn^{1/3}$ over the same window gives $B\simeq4.30905$. The difference of about $0.36\%$ measures finite-order consistency of the KT-motivated forms under the saddle-point assumptions; the two sequences derive from the same susceptibility and can have different subleading corrections.

Table~\ref{tab:app_derivative_scan} gives the paired temperature and exponent estimates. Figure~\ref{fig:critical_convergence} compares the temperature estimates from logarithmic derivatives and differential approximants. The full curvature and derivative scans are tabulated in \texttt{curvature\_pade\_grid.csv} and \texttt{derivative\_pade\_scan.csv}.
\section{Corrections to Scaling and Limits of Finite-Order Inference}\label{app:corrections}
\subsection{Analytic and nonanalytic ratio corrections}\label{app:ratio_corrections}
We examine the dependence of the inferred critical parameters on subleading corrections by fitting the coefficient ratios. For $r_n=b_n/b_{n-1}$, the fixed-$\sigma=1/2$ fits over $33\leq n\leq45$ are
\begin{equation}
 \begin{aligned}
 r_n &=\lambda\Big(1-\frac{1}{2n}\Big)
       +\frac{c_2}{n^2}+\frac{c_3}{n^3},\\
 r_n &=\lambda\Big(1-\frac{1}{2n}\Big)
       +\frac{d_{3/2}}{n^{3/2}}
       +\frac{d_2}{n^2}+\frac{d_{5/2}}{n^{5/2}}.
 \end{aligned}
 \label{eq:app_ratio_fits}
\end{equation}
They give $T_c/J=1.525299272$ and $1.525589109$, respectively. A free-exponent integer-power fit gives $T_c/J=1.525663712$ with $\sigma_{\rm eff}=0.47253$, whereas a free-exponent half-integer fit gives $T_c/J=1.525052396$ with $\sigma_{\rm eff}=0.63535$. This spread reflects the correction hierarchy and fitting window, not an uncertainty calibrated by sampling noise.

\subsection{Withheld-coefficient tests of pole and transfer models}\label{app:withheld_poles}
As a finite-order predictive check, the $H_0$, $H_1$, and $H_2$ Pad\'e approximants fitted through $N=40$ were continued without refitting to predict $b_{41},\ldots,b_{45}$. Their relative root-mean-square errors are $1.88\times10^{-15}$, $3.46\times10^{-12}$, and $1.76\times10^{-15}$, respectively, using $[19/19]$, $[19/19]$, and $[18/19]$. Small finite-step prediction errors do not establish the singularity location.

We also performed a fixed-temperature, fixed-$\sigma=1/2$ comparison with the same four-amplitude transfer basis for each hypothesis. Writing $(a)_n=a(a+1)\cdots(a+n-1)$, with $(a)_0=1$, $b_n/\lambda^n$ was modeled as a linear combination of $(1/2)_n/n!$, $1/n$, $(-1/2)_n/n!$, and $(-3/2)_n/n!$.  Relative least-squares fitting on $28\leq n\leq40$ and testing on $41\leq n\leq45$ gives relative RMS errors $4.62\times10^{-6}$ for $T_c/J=1.525325$, $1.65\times10^{-5}$ for $T_c/J=1/0.6552$, and $9.12\times10^{-5}$ for $T_c/J=1.544$.  Within this correction family, the lower temperature gives the smallest prediction error. Since the temperatures and fitting form were selected retrospectively and additional correction amplitudes reduce the differences, the comparison does not exclude higher temperatures independently of the correction ansatz.

\subsection{Withheld-coefficient prediction from curvature}\label{app:withheld_curvature}
We test the direct curvature continuation against the five known orders not used in a fit through $N=40$. From a Pad\'e approximant to $D_{40}$, extend its Taylor coefficients using the denominator recurrence. Integrate the resulting curvature with $u_{n}=2u_{n-1}-u_{n-2}+d_n$ and $b_n=b_{n-1}u_n/n$, initialized with the exact last known $u$ and $b$. For the eight approximants passing screening at $N=40$, the relative RMS error on $b_{41},\ldots,b_{45}$ ranges from $5.36\times10^{-16}$ to $1.05\times10^{-9}$; for $d_{41},\ldots,d_{45}$ it ranges from $2.01\times10^{-9}$ to $1.68\times10^{-3}$. The prediction errors for all approximants, including those excluded by the screening criteria, are tabulated in \texttt{curvature\_withheld\_41\_45.csv}. Errors for the original $b_n$ can be much smaller than the errors for curvature because integrating the second differences suppresses the effect of small local curvature errors. The tests quantify prediction errors at the next five orders, not the error of the infinite-order extrapolation.
\subsection{Correction dependence of the effective exponent}\label{app:exponent_corrections}
To examine whether the leading singularity exponent can be separated from analytic corrections, consider the truncated transfer family
\begin{equation}
 F_{K}(x)=\sum_{k=0}^{K}C_k(1-\lambda x)^{k-\sigma}
 \label{eq:app_transfer_family}
\end{equation}
for $F=\log\chi$, where $K$ is the truncation index, not the physical coupling. Its nonconstant coefficients can be fitted directly to $b_n$; $\sigma$ may be held at $1/2$ or allowed to vary.  At equal parameter counts, $K=3$ with free $\sigma$ and $K=4$ with fixed $\sigma=1/2$ both have six fitted parameters, including $\lambda$.

On the fitting window $30\le n\le40$, the free-$\sigma$ $K=3$ fit gives $\sigma\simeq0.4747$ and a relative RMS prediction error $1.06\times10^{-7}$ on the withheld $b_{41},\ldots,b_{45}$. The equal-parameter fixed-$\sigma=1/2$, $K=4$ fit gives $2.31\times10^{-8}$ on the same interval. On $35\le n\le45$, the free-$\sigma$ fit instead gives $\sigma\simeq0.4926$, and the fixed-$1/2$ model remains competitive in fitting accuracy. The fits minimize relative coefficient residuals, eliminating the linear amplitudes and numerically solving for the remaining parameters; the solutions are obtained by local optimization, without establishing global optimality. Thus these values are \emph{effective exponents within a specified correction family}, not a demonstrated departure from KT scaling. Ordinary and logarithmic correction terms, the fitting window, and the observable representation can change the preferred exponent even when nearby coefficients are predicted very accurately.

The reversal of $\rho_n$ does not alter this conclusion: both fixed-$\sigma=1/2$ and free-$\sigma$ correction families can reproduce its sign on sufficiently late fitting windows.  Neither the reversal nor the extremely small retrospective prediction errors identify a unique limiting value of $\sigma$.

\subsection{Branch-aware curvature continuation}\label{app:branch_continuation}
The endpoint corrections in Appendix~\ref{app:endpoint_branches} motivate an alternative to rational continuation alone. To test their effect on the extrapolation, consider
\begin{equation}
 D(z)\simeq\frac{P_L(z)+S_K(z)\Phi(z)}{Q_M(z)},\quad Q_M(0)=1,
 \label{eq:branch_aware_model}
\end{equation}
where $L,K,M$ are the degrees of $P_L,S_K,Q_M$, respectively, and $\Phi(z)=(1-z)^{3/2}$ or $(1-z)^2\log(1-z)$. Matching the Taylor coefficients of $Q_MD-P_L-S_K\Phi$ through degree $N-4$ yields a linear system for the polynomial coefficients. Both branch functions and their first derivatives vanish at $z=1$; nevertheless their amplitudes affect the fitted regular terms and hence the estimates from Eq.~\eqref{eq:curvature_tc_endpoint}.

For the series truncated at order 40, with $M=6$, $K=0$ and $L=29$, the fractional branch gives $T_c/J=1.525317858$, $\sigma_{\rm eff}=0.502596$; the logarithmic branch gives $1.525322983$ and $0.501391$. Fitting through order 36 with the same $M,K$ and predicting the four withheld curvatures gives relative RMS errors $3.11\times10^{-7}$ and $2.59\times10^{-7}$, respectively. Increasing the branch-prefactor degree to $K=1$ (and reducing $L$ to 28) at $N=40$ shifts the corresponding exponents to $0.508969$ and $0.505361$. The two correction structures are difficult to distinguish from the finite prefix. In particular, the fit quality and closeness to $1/2$ do not establish which endpoint branch dominates. The degree scans for these models are available in \texttt{branch\_endpoint\_models.csv}.

\subsection{Susceptibility-coefficient curvature diagnostic}\label{app:A_curvature}
For the positive $A_n$ in Eq.~\eqref{eq:chi_series}, define the discrete logarithmic curvature
\begin{equation}
 K_n=\log\frac{A_n^2}{A_{n-1}A_{n+1}}.
 \label{eq:app_curvature}
\end{equation}
Direct rational cross-product tests on the coefficients in Table~\ref{tab:exactcoeffs} establish
\begin{equation}
 K_n>0\quad(2\le n\le44),\qquad
 K_n>K_{n+1}\quad(2\le n\le43).
 \label{eq:app_curvature_inequalities}
\end{equation}
The first inequality is equivalent to $A_n^2>A_{n-1}A_{n+1}$, and the second to $A_n^3A_{n+2}>A_{n-1}A_{n+1}^3$.  Thus $A_n/A_{n-1}$ decreases in this range, unlike the logarithmic-coefficient ratio $r_n=b_n/b_{n-1}$.

For the KT-motivated saddle-point model in Eq.~\eqref{eq:coefficient_saddle}, taking the second difference removes $\alpha+n\log\lambda$ identically and gives
\begin{equation}
 K_n=\frac{2B}{9}n^{-5/3}-\frac56 n^{-2}+\cdots,
 \label{eq:app_curvature_KT}
\end{equation}
provided the omitted remainder has sufficiently regular finite differences.  The curvature thus probes stretched-exponential growth without fixing $\lambda$. The effective stretching exponent $q_{\mathrm{eff}}(n)=2+\log(K_{n+1}/K_{n-1})/\log[(n+1)/(n-1)]$ gives $q_{\mathrm{eff}}(43)\simeq0.4413$, rather than the KT value $q=1/3$; this finite-order estimate is sensitive to the subleading $n^{-2}$ term and other corrections.

\subsection{Limits of inference from a finite coefficient prefix}\label{app:finite_prefix}
To clarify which conclusions cannot follow from 46 exact coefficients alone, we construct a family of continuations with the same finite Taylor prefix but arbitrarily located singularities.  Let $P_{45}(x)=\sum_{n=1}^{45}b_nx^n$, using the exact positive $b_n$ obtained here.  For arbitrary $\lambda>0$, $\sigma>0$, and $C>0$, define
\begin{equation}
 Q_{45}(x)=\sum_{n=0}^{45}\frac{(\sigma)_n}{n!}(\lambda x)^n
 \label{eq:app_trunc_power}
\end{equation}
and construct $\widetilde\chi(x)=\exp[\widetilde F(x)]$, where
\begin{equation}
 \widetilde F(x)=P_{45}(x)+C\big[(1-\lambda x)^{-\sigma}-Q_{45}(x)\big].
 \label{eq:app_finite_prefix}
\end{equation}
The bracket begins at order $x^{46}$, so $\widetilde\chi$ has exactly the same first 46 susceptibility coefficients $A_0,\ldots,A_{45}$ as $\chi$.  The Taylor coefficients of $\widetilde F$ are positive at every nonconstant order, and hence so are those of $\widetilde\chi$.  Nevertheless, $\widetilde F$ has a leading singularity of exponent $\sigma$ at $x=\lambda^{-1}$, whose location is arbitrary.  This construction is \emph{not} asserted to be the susceptibility of any Ising Hamiltonian; it shows only that the exact finite prefix and coefficient positivity do not by themselves fix the physical singularity or its exponent.
\section{Monte Carlo Methods and Finite-Size Scaling}\label{app:mc}
\subsection{Long-range cluster algorithm}\label{sec:mc_method}
We use the Wolff single-cluster algorithm~\cite{Wolff1989} adapted to long-range couplings. Following Refs.~\cite{LuijtenBlote1995,FukuiTodo2009}, bonds from the cluster boundary are activated as a Poisson process: the total activation rate $\lambda_{\rm tot}=\sum_{r\ne0}[-\ln(1-p_r)]$, with $p_r=1-e^{-2K\pi^2w_L(r)}$, fixes the number of trial bonds per added site, and each trial distance is drawn in $O(1)$ time with Walker's alias method~\cite{Walker1977}. The cost per cluster site is thus independent of the interaction range, which makes rings with $L=2^{24}\simeq1.7\times10^7$ sites accessible. The implementation was checked against exact enumeration of $\langle m^2\rangle_L$ for small rings.

\subsection{Simulation parameters and statistics}\label{app:mc_statistics}
Simulations were performed for $L=4^k$ with $2\le k\le12$ ($16\le L\le16\,777\,216$), complemented by intermediate sizes $L=2^{2k+1}$, on a grid of couplings $0.62\le K\le0.70$. The grid is refined to steps of $0.0025$ in $0.6525\le K\le0.665$ for all sizes, with an additional coupling $K=0.656$ for all $L=4^k$, close to the critical point; extra points at steps of $0.001$ near the size-dependent pseudocritical region were used for the smaller sizes. Error bars are standard errors over $10$--$1000$ bins per point.
Each run consists of $10^3$ thermalization updates followed by $100$ bins of $10^4$ measurements or $1000$ bins of $10^3$ measurements, with one single-cluster update between measurements. Near $K_c$ the mean cluster size is $\langle|C|\rangle=L\langle m^2\rangle\simeq0.8\,L$, and for $K\ge0.65$ the integrated autocorrelation time of $m^2$ is smaller than one cluster update. Consecutive measurements are therefore nearly independent, and the bins are uncorrelated.

\begin{figure}[!htbp]
 \centering
 \includegraphics[width=\columnwidth]{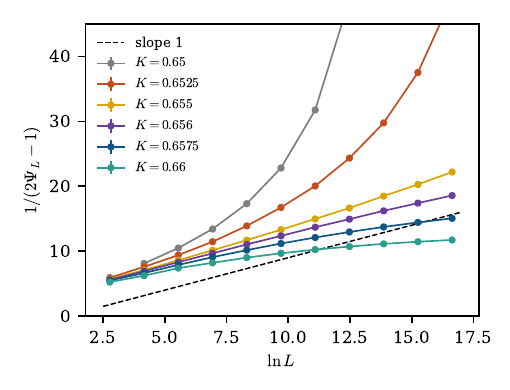}
 \caption{Slope test: $Y_L=1/(2\Psi_L-1)$ versus $\ln L$ for $16\le L\le2^{24}$ at six couplings. At $K_c$ the KT form~\eqref{eq:mc_kt_fss} predicts slope one (dashed line, arbitrary offset). Error bars are smaller than the symbols. 
 }
 \label{fig:mc_slope}
\end{figure}

\begin{table}[!htbp]
\caption{Local slopes $s_L(K)$, Eq.~\eqref{eq:mc_local_slope}, between $L$ and $4L$. At $K_c$ the slopes tend to one.}\label{tab:mc_slopes}
\begin{ruledtabular}
\begin{tabular}{rcccc}
$L$ & $K=0.6525$ & $0.655$ & $0.656$ & $0.6575$\\
\hline
1024     & 1.757(23) & 1.126(18) & 0.995(19) & 0.783(13)\\
4096     & 2.054(17) & 1.162(12) & 0.949(22) & 0.735(8)\\
16384    & 2.386(25) & 1.196(13) & 0.965(24) & 0.668(14)\\
65536    & 3.094(60) & 1.212(24) & 0.893(24) & 0.613(18)\\
262144   & 3.92(10)  & 1.327(33) & 0.923(25) & 0.561(17)\\
1048576  & 5.60(15)  & 1.294(36) & 0.861(27) & 0.502(16)\\
4194304  & 8.35(22)  & 1.380(39) & 0.840(27) & 0.450(16)\\
\end{tabular}
\end{ruledtabular}
\end{table}

\subsection{Finite-size scaling form and slope test}\label{sec:mc_slope}
Integrating the lowest-order Kosterlitz flow~\cite{Kosterlitz1976} up to the scale $\ell=\ln(L/L_0)$ gives, near $K_c$,
\begin{equation}
\begin{aligned}
 \left(\frac{\Psi_L}{\Psi_c}-1\right)\ell&=\mathcal F(u),\qquad
 u=a\,(K-K_c)\,\ell^{2},\\
 \mathcal F(u)&=\sqrt u\,\coth\sqrt u ,
\end{aligned}
 \label{eq:mc_kt_fss}
\end{equation}
where $a>0$ and $L_0$ are nonuniversal scaling parameters. The function has $\mathcal F(0)=1$ and is analytically continued to $\mathcal F(u)=\sqrt{|u|}\cot\sqrt{|u|}$ for $u<0$~\cite{WeberMinnhagen1988,FukuiTodo2009}. At $K=K_c$ and $\Psi_c=1/2$, Eq.~\eqref{eq:mc_kt_fss} gives $1/(2\Psi_L-1)=\ln L+\mathrm{const}$: plotted against $\ln L$, the quantity $Y_L=1/(2\Psi_L-1)$ [Eq.~\eqref{eq:mc_psi}] 
is a straight line of slope exactly one. Expanding $\mathcal F(u)\simeq1+u/3$ gives $Y_L=\ell-a(K-K_c)\ell^3/3+\cdots$ and hence $\mathrm dY_L/\mathrm d\ln L\simeq1-a(K-K_c)\ell^2$. For $K<K_c$ the slope exceeds one and grows with $L$; for $K>K_c$ it falls below one and decreases. This \emph{slope test} locates $K_c$ using the leading local KT finite-size form and the scaled jump $\Psi_c=1/2$, without fitting the full scaling function or determining $L_0$. That value is the saturated bound of Ref.~\cite{AizenmanEtAl1988} [Eq.~\eqref{eq:jump_equality}] and is tested separately below.

Figure~\ref{fig:mc_slope} shows $Y_L$ against $\ln L$. For $K\le0.6525$ the curves bend upwards (disordered behavior); for $K\ge0.6575$ they flatten (ordered behavior). The two couplings closest to the transition lie on opposite sides: $K=0.655$ just on the disordered side, $K=0.656$ just on the ordered side. Quantitatively, the local slope between $L$ and $4L$, Eq.~\eqref{eq:mc_local_slope}, is listed in Table~\ref{tab:mc_slopes}. The slope increases with size at $K=0.655$ and decreases at $K=0.656$ and $0.6575$. The change of trend is therefore located between $0.655$ and $0.656$, i.e.\ $1.5244<T_c/J<1.5267$ already at the level of this qualitative criterion.

\subsection{Local-slope interpolation and extrapolation}\label{app:mc_interpolation}
For each pair $(L,4L)$ we determine the coupling $K^*_L$ at which $s_L(K)=1$ by interpolating in $K$. Since $s_L$ is close to exponential in $K$, we interpolate $\ln s_L$, either linearly between the two bracketing couplings $0.655$ and $0.656$, or quadratically over $0.655\le K\le0.6575$; interpolating $s_L-1$ instead changes $K^*_L$ by at most $5\times10^{-5}$. Statistical errors come from Gaussian resampling of the input data. The results are shown in Fig.~\ref{fig:mc_kstar} and Table~\ref{tab:mc_kstar}. A quadratic interpolation of $s_L-1$ over the wider range $0.6525\le K\le0.66$, excluding $K=0.656$, gives values about $10^{-4}$ higher, indicating sensitivity to the curvature of $s_L(K)$.

From $L=1024$ onwards, $K^*_L$ varies by less than $4\times10^{-4}$ over more than four decades in $L$, with a weak downward drift: the weighted means over the pairs with $L\ge1024$ are $0.65569(3)$ (linear) and $0.65569(3)$ (quadratic), with $\chi^2/\mathrm{dof}\simeq1.8$, while a fit $K^*_L=K_c+c/\ln^2(2L)$ gives $K_c=0.65558(6)$ and $0.65556(6)$, respectively; dropping the pairs with $L<16384$ changes these numbers by less than $3\times10^{-5}$. Since the leading KT corrections to $K^*_L$ decay at least as fast as $1/\ln^2L$, we take the range between the mean and the extrapolated values as the systematic uncertainty and quote the estimate in Eq.~\eqref{eq:mc_kc}.

\begin{table}[!htbp]
\caption{Couplings $K^*_L$ where $s_L=1$, from linear interpolation of $\ln s_L$ between $K=0.655$ and $0.656$, and from quadratic interpolation over $0.655\le K\le0.6575$.}\label{tab:mc_kstar}
\begin{ruledtabular}
\begin{tabular}{rrcc}
$L$ & $4L$ & $K^*_L$ (linear) & $K^*_L$ (quadratic)\\
\hline
1024    & 4096     & 0.65596(16) & 0.65596(14)\\
4096    & 16384    & 0.65574(9)  & 0.65573(10)\\
16384   & 65536    & 0.65583(10) & 0.65584(10)\\
65536   & 262144   & 0.65563(6)  & 0.65561(8)\\
262144  & 1048576  & 0.65578(6)  & 0.65577(7)\\
1048576 & 4194304  & 0.65563(6)  & 0.65562(6)\\
4194304 & 16777216 & 0.65565(5)  & 0.65563(6)\\
\end{tabular}
\end{ruledtabular}
\end{table}

\subsection{Free jump amplitude}\label{sec:mc_free_psic}
The slope test generalizes to arbitrary $\Psi_c$ by replacing $Y_L$ with $1/(\Psi_L/\Psi_c-1)$. For a wrong $\Psi_c$, the sequence $K^*_L(\Psi_c)$ drifts with $L$: for $\Psi_c=0.494$ or $0.506$ the drift exceeds twenty reported standard deviations over the range $1024\le L\le2^{24}$. Requiring the sequence to be flat (no linear trend in $1/\ln^2L$) yields, over the interpolation schemes and the minimal sizes $L_{\min}=1024$ or $16384$,
\begin{equation}
\begin{aligned}
 \Psi_c&=0.4986(10),\\
 K_c&=0.6554(2),\qquad T_c/J=1.5258(5).
\end{aligned}
 \label{eq:mc_free}
\end{equation}
The fitted jump differs from $1/2$ by 1.4 standard deviations using the quoted statistical error, which is smaller than that of Ref.~\cite{LuijtenMessingfeld2001}. The result is consistent with the jump equality~\eqref{eq:jump_equality} of Ref.~\cite{Bhattacharya2026}. The weak drift of $K^*_L$ at $\Psi_c=1/2$ noted above is what drives the fitted $\Psi_c$ slightly below $1/2$; its significance (1--2.5 reported standard deviations depending on the scheme) is too low to distinguish a small deviation of $\Psi_c$ from residual corrections to Eq.~\eqref{eq:mc_kt_fss}. Global fits of Eq.~\eqref{eq:mc_kt_fss} over the whole window $0.65\le K\le0.665$ are not adequate at the present precision: even with an added $1/\ell^2$ correction their $\chi^2/\mathrm{dof}$ exceeds $20$. The local slope test needs the KT form only in the immediate vicinity of $K_c$.

\section{Magnetization Jump and Comparison with Earlier Results}\label{sec:jump}
\subsection{Universal-jump relation}\label{app:jump_relation}
The inverse-square chain has a discontinuous spontaneous magnetization at its transition.  Let $m_c$ denote the positive one-sided magnetization at the critical coupling, defined with the thermodynamic limit taken before the vanishing positive-field limit.  A useful dimensionless order parameter is $\Psi(\beta)=\beta Jm(\beta)^2$, with critical ordered-side value $\Psi_c=\beta_cJm_c^2$.  For the Hamiltonian in Eq.~\eqref{eq:hamiltonian}, the established ordered-side inequality reads \cite{AizenmanEtAl1988}
\begin{equation}
 2\beta J\,m(\beta)^2\geq 1,
 \qquad \beta\geq\beta_c,
 \label{eq:jump_inequality}
\end{equation}
and hence $2\beta_c Jm_c^2\geq1$ at the ordered-side critical limit.  A recent preprint reports a proof of the stronger critical equality $2\beta_c B_{\infty}m_c^2=1$ for translation-invariant ferromagnetic chains with $r^2J_r\to B_{\infty}>0$ \cite{Bhattacharya2026}.  Here $J_r=J/r^2$ and $B_{\infty}=J$, giving
\begin{equation}
 2\beta_c Jm_c^2=1,\qquad
 m_c=\sqrt{\frac{T_c}{2J}}\quad (k_B=1).
 \label{eq:jump_equality}
\end{equation}
If the reported equality holds, it sets $\Psi_c=1/2$, in agreement with the critical scaled-jump behavior observed in earlier simulations. Combining it with the series estimate $T_c/J\simeq1.52533$ gives
\begin{equation}
 m_c\simeq0.8733.
 \label{eq:series_jump}
\end{equation}

If, \emph{in addition} to the assumptions of the conditional temperature
enclosure of Eq.~\eqref{eq:conditional_general_bound}, the jump
equality \eqref{eq:jump_equality} of Ref.~\cite{Bhattacharya2026} holds, monotonicity of the square root
transfers that enclosure to the critical magnetization:
\begin{equation}
 0.87328380<m_c\le0.87331303.
 \label{eq:conditional_jump_bound}
\end{equation}
The displayed decimal endpoints are rounded outwards. This is a
\emph{conditional} implication, not an independently determined
magnetization interval; it requires the additional jump-equality
hypothesis.

\subsection{Comparison of critical-temperature estimates}\label{sec:mc_previous}
\begin{table*}[t]
\caption{Critical coupling and temperature of the inverse-square Ising chain in the convention of Eq.~\eqref{eq:hamiltonian}. Values in parentheses were converted from the quoted quantity.}\label{tab:mc_comparison}
\begin{ruledtabular}
\begin{tabular}{llll}
Source & Method & $K_c=\beta_cJ$ & $T_c/J$\\
\hline
This work & series, order 45 & ($0.65560$) & $1.52533$\\
This work & MC slope test, $\Psi_c=1/2$ & $0.65564(10)$ & $1.5252(2)$\\
This work & MC slope test, $\Psi_c=0.4986(10)$ & $0.6554(2)$ & $1.5258(5)$\\
Ref.~\cite{LuijtenMessingfeld2001} & ordered side, $\Psi_c=1/2$ & $0.6552(2)$ & ($1.5262(5)$)\\
Ref.~\cite{LuijtenMessingfeld2001} & high-$T$ FSS, $\Psi_c=1/2$ & $0.6555(4)$ & ($1.5256(9)$)\\
Ref.~\cite{LuijtenMessingfeld2001} & high-$T$ FSS, $\Psi_c=0.496(3)$ & $0.6548(14)$ & ($1.527(3)$)\\
Ref.~\cite{FukuiTodo2009} & KT collapse, $\Psi_c=1/2$ & ($0.65454(4)$) & $1.52780(9)$\\
Ref.~\cite{TowerEtAl2026} & $Q_L$ peak & ($0.6477(13)$) & $1.544(3)$\\
Ref.~\cite{TowerEtAl2026} & Binder crossings & ($0.6502(8)$) & $1.538(2)$\\
Ref.~\cite{TowerEtAl2026} & Thouless-jump matching & ($0.6567(4)$) & $1.5228(9)$\\
Ref.~\cite{TowerEtAl2026} & AYK RG & ($0.6423(12)$) & $1.557(3)$\\
\end{tabular}
\end{ruledtabular}
\end{table*}

\paragraph*{Luijten and Me\ss{}ingfeld (2001).}
Ref.~\cite{LuijtenMessingfeld2001} simulated periodically imaged rings with $L\le10^6$ using the long-range cluster algorithm of Ref.~\cite{LuijtenBlote1995}. The central observable is the scaled order parameter $\Psi_L(K)$ of Eq.~\eqref{eq:mc_psi}, whose thermodynamic limit jumps from $0$ to $\Psi_c\ge1/2$ at $K_c$~\cite{AizenmanEtAl1988} [cf.\ Eq.~\eqref{eq:jump_inequality}]. An ordered-side extrapolation gave $\Psi_c=0.49(2)$. The fixed- and free-jump estimates from the ordered side and high-temperature finite-size analyses are listed in Table~\ref{tab:mc_comparison}, with $\Psi_c=0.496(3)$ in the free-jump high-temperature fit.

\paragraph*{Fukui and Todo (2009).}
Ref.~\cite{FukuiTodo2009} introduced an $O(N)$ cluster algorithm and simulated the same periodically imaged rings for $L\le2^{20}$. They collapsed the data onto the KT form $(2\Psi_L-1)\ln(L/L_0)=F\big[(T/T_c-1)\ln^2(L/L_0)\big]$~\cite{WeberMinnhagen1988}, with $\Psi_c=1/2$ imposed and only $T_c$ and $L_0$ as free parameters.

\paragraph*{Tower \emph{et al.} (2026).}
Ref.~\cite{TowerEtAl2026} used minimal-image boundary conditions, with the bare coupling $J/\min(r,L-r)^2$, and sizes up to $L=7.3\times10^4$; the finite-size analysis uses $1000\le L\le40\,000$. Pseudocritical temperatures from the peak of $Q_L=\langle m^2\rangle-\langle|m|\rangle^2$ were extrapolated as $T_c(L)=T_c+A/(\ln L+B)^2$, with $B=1.57$ chosen empirically. The study also uses Binder-cumulant crossings and Thouless-jump matching (Table~\ref{tab:mc_comparison}). The latter is not adopted as the critical-temperature estimate in that study, on the grounds that moment-based estimators are biased by bimodal magnetization distributions. Boundary conditions change finite-size corrections but not the bulk $K_c$, so all these numbers can be compared directly.

\begin{figure}[!htbp]
\centering\includegraphics[width=\columnwidth]{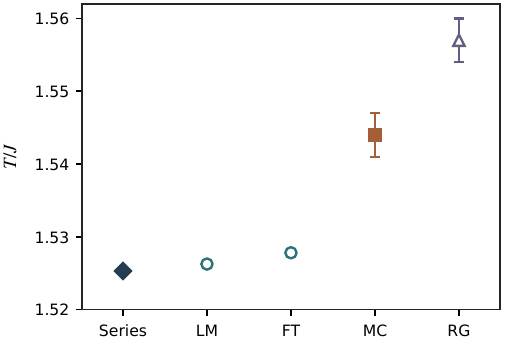}
\caption{Critical-temperature comparison in the common $J/r^2$ convention. The series marker represents the preferred estimate rounded to the plot scale, without an uncertainty whisker. Whiskers show the quoted numerical uncertainties of the earlier estimates; the 2001 finite-size fit assumes $\Psi_c=1/2$. The present MC values are listed in Table~\ref{tab:mc_comparison}.}\label{fig:jump_comparison}
\end{figure}

The values are compared in Table~\ref{tab:mc_comparison} and, for the series and earlier determinations, Fig.~\ref{fig:jump_comparison}. The series temperature is closest to the 2001 high-temperature finite-size result; the 2009 estimate is higher by about $0.0025$. The central temperatures of the earlier ordered-side and cluster estimates lie above the conditional KT enclosure. This comparison does not exclude those values: if a higher temperature were established, at least one of the exponent, estimator-limit or tail-sign hypotheses of Eq.~\eqref{eq:conditional_general_bound} would fail.

\subsection{Minimal-image simulations}\label{sec:mc_binder}
To compare directly with Ref.~\cite{TowerEtAl2026}, we repeated their simulations with the same minimal-image coupling $J/\min(r,L-r)^2$, using the cluster algorithm of Appendix~\ref{sec:mc_method}, for $L=2^{10},\dots,2^{22}$ (i.e.\ up to $L\simeq4.2\times10^6$, about $60$ times larger than in Ref.~\cite{TowerEtAl2026}) and $1.50\le T/J\le1.80$. In the common range of sizes the temperatures $T_{\max}(L)$ of the maximum of $Q_L=\langle m^2\rangle-\langle|m|\rangle^2$ agree with those of Ref.~\cite{TowerEtAl2026}, e.g.\ $T_{\max}=1.6953(11)$ for $L=2^{11}$ and $1.6208(2)$ for $L=2^{16}$. They keep decreasing at larger sizes, down to $T_{\max}=1.5819(6)$ for $L=2^{22}$. The crossings of the Binder cumulant $U_4=1-\langle m^4\rangle/(3\langle m^2\rangle^2)$~\cite{Binder1981} between $L$ and $2L$ decrease from $T_\times=1.5880(13)$ for $L=2^{10}$ to $1.5402(19)$ for $L=2^{21}$; up to $L\simeq10^6$ they coincide within errors with the crossings computed with periodically imaged rings (not shown), so the boundary conditions have no visible effect on them.

Fitting $T_{\max}(L)$ to $T_c+A/(\ln L+B)^2$ with $B=+1.57$ fixed (Ref.~\cite{TowerEtAl2026} quotes $B=-1.57$, but its data correspond to $B=+1.57$) on essentially their range of sizes, $L\le65536$, reproduces the estimate of Ref.~\cite{TowerEtAl2026}, $T_c/J=1.538(1)$. Including the larger sizes, this fixed-$B$ form is excluded ($\chi^2/\mathrm{dof}\simeq6$). With $B$ free, the fits are good and give $T_c/J=1.5266(12)$ from $T_{\max}$ and $1.524(3)$ from the Binder crossings, in agreement with Eq.~\eqref{eq:mc_kc} and with the series value. The difference with Ref.~\cite{TowerEtAl2026} therefore comes from the extrapolation, not from the simulations. Note that the pseudocritical temperatures alone do not fix the form of the corrections: a $1/(\ln L+B)$ law fits equally well and gives $T_c/J\simeq1.49$--$1.50$.

\subsection{Finite-size effects and comparison of methods}\label{sec:mc_comparison}
The MC uncertainty in Eq.~\eqref{eq:mc_kc} exceeds the width of the conditional KT enclosure from Eq.~\eqref{eq:conditional_general_bound}; the two intervals overlap, but the MC precision cannot test the enclosure. The MC result agrees with the high-temperature analysis of Ref.~\cite{LuijtenMessingfeld2001} and lies above their ordered-side central coupling. It disfavors $K_c=0.65454(4)$ of Ref.~\cite{FukuiTodo2009}: at $K=0.655>0.65454$ the local slope grows with $L$ up to $2^{24}$ (Table~\ref{tab:mc_slopes}), which is consistent with disordered behavior in the local scaling regime. The two-parameter collapse of Ref.~\cite{FukuiTodo2009} neglects corrections to Eq.~\eqref{eq:mc_kt_fss}, which may contribute to the shift. The estimates of Ref.~\cite{TowerEtAl2026} from $Q_L$ peaks, Binder crossings and RG are disfavored by the slope test: at $K=0.6525$ ($T/J=1.5326$), already below both, the local slope grows from $1.76$ to $8.35$ for $2^{10}\le L\le2^{22}$ (Table~\ref{tab:mc_slopes}), and the $Q_L$-peak value is traced to its extrapolation in Appendix~\ref{sec:mc_binder}, where the modulus observable $Q_L$ favored in Ref.~\cite{TowerEtAl2026} also gives $T_c/J=1.5266(12)$, so the moment-based slope test is not contradicted by it; their Thouless-jump estimate, $1.5228(9)$, is the closest of the estimates in that study to ours. With the jump equality~\eqref{eq:jump_equality}, Eq.~\eqref{eq:mc_kc} gives $m_c=\sqrt{T_c/2J}=0.8733(1)$, in agreement with the series value~\eqref{eq:series_jump}.

The two approaches also differ in the observables. Our exact series concerns $\chi_L=L\langle m^2\rangle_{L,0}$ in the zero-field, spin-flip-symmetric finite ring, whereas Ref.~\cite{TowerEtAl2026} emphasizes the modulus combination $Q_L=\langle m^2\rangle_{L,0}-\langle|m|\rangle_{L,0}^2$ and its finite-size peak.  That study argues that bimodal magnetization distributions above $T_c$ bias moment-based pseudocritical estimates downward and explicitly models logarithmically slow finite-size corrections \cite{TowerEtAl2026}.  The exact thermodynamic coefficients bypass this finite-size moment-estimator bias, providing a complementary critical-temperature determination from the disordered phase.  


\begin{thebibliography}{65}%
\makeatletter
\providecommand \@ifxundefined [1]{%
 \@ifx{#1\undefined}
}%
\providecommand \@ifnum [1]{%
 \ifnum #1\expandafter \@firstoftwo
 \else \expandafter \@secondoftwo
 \fi
}%
\providecommand \@ifx [1]{%
 \ifx #1\expandafter \@firstoftwo
 \else \expandafter \@secondoftwo
 \fi
}%
\providecommand \natexlab [1]{#1}%
\providecommand \enquote  [1]{``#1''}%
\providecommand \bibnamefont  [1]{#1}%
\providecommand \bibfnamefont [1]{#1}%
\providecommand \citenamefont [1]{#1}%
\providecommand \href@noop [0]{\@secondoftwo}%
\providecommand \href [0]{\begingroup \@sanitize@url \@href}%
\providecommand \@href[1]{\@@startlink{#1}\@@href}%
\providecommand \@@href[1]{\endgroup#1\@@endlink}%
\providecommand \@sanitize@url [0]{\catcode `\\12\catcode `\$12\catcode
  `\&12\catcode `\#12\catcode `\^12\catcode `\_12\catcode `\%12\relax}%
\providecommand \@@startlink[1]{}%
\providecommand \@@endlink[0]{}%
\providecommand \url  [0]{\begingroup\@sanitize@url \@url }%
\providecommand \@url [1]{\endgroup\@href {#1}{\urlprefix }}%
\providecommand \urlprefix  [0]{URL }%
\providecommand \Eprint [0]{\href }%
\providecommand \doibase [0]{https://doi.org/}%
\providecommand \selectlanguage [0]{\@gobble}%
\providecommand \bibinfo  [0]{\@secondoftwo}%
\providecommand \bibfield  [0]{\@secondoftwo}%
\providecommand \translation [1]{[#1]}%
\providecommand \BibitemOpen [0]{}%
\providecommand \bibitemStop [0]{}%
\providecommand \bibitemNoStop [0]{.\EOS\space}%
\providecommand \EOS [0]{\spacefactor3000\relax}%
\providecommand \BibitemShut  [1]{\csname bibitem#1\endcsname}%
\let\auto@bib@innerbib\@empty
\bibitem [{\citenamefont {Berezinskii}(1971)}]{Berezinskii1971}%
  \BibitemOpen
  \bibfield  {author} {\bibinfo {author} {\bibfnamefont {V.~L.}\ \bibnamefont
  {Berezinskii}},\ }\href
  {https://www.jetp.ras.ru/cgi-bin/e/index/e/32/3/p493?a=list} {\bibfield
  {journal} {\bibinfo  {journal} {Sov. Phys. JETP}\ }\textbf {\bibinfo {volume}
  {32}},\ \bibinfo {pages} {493} (\bibinfo {year} {1971})}\BibitemShut
  {NoStop}%
\bibitem [{\citenamefont {Kosterlitz}\ and\ \citenamefont
  {Thouless}(1973)}]{KosterlitzThouless1973}%
  \BibitemOpen
  \bibfield  {author} {\bibinfo {author} {\bibfnamefont {J.~M.}\ \bibnamefont
  {Kosterlitz}}\ and\ \bibinfo {author} {\bibfnamefont {D.~J.}\ \bibnamefont
  {Thouless}},\ }\href {https://doi.org/10.1088/0022-3719/6/7/010} {\bibfield
  {journal} {\bibinfo  {journal} {J. Phys. C}\ }\textbf {\bibinfo {volume}
  {6}},\ \bibinfo {pages} {1181} (\bibinfo {year} {1973})}\BibitemShut
  {NoStop}%
\bibitem [{\citenamefont {Cardy}(1996)}]{Cardy1996}%
  \BibitemOpen
  \bibfield  {author} {\bibinfo {author} {\bibfnamefont {J.}~\bibnamefont
  {Cardy}},\ }\href@noop {} {\emph {\bibinfo {title} {{Scaling and
  Renormalization in Statistical Physics}}}}\ (\bibinfo  {publisher} {Cambridge
  University Press},\ \bibinfo {address} {Cambridge},\ \bibinfo {year}
  {1996})\BibitemShut {NoStop}%
\bibitem [{\citenamefont {Aharony}\ and\ \citenamefont
  {Fisher}(1983)}]{AharonyFisher1983}%
  \BibitemOpen
  \bibfield  {author} {\bibinfo {author} {\bibfnamefont {A.}~\bibnamefont
  {Aharony}}\ and\ \bibinfo {author} {\bibfnamefont {M.~E.}\ \bibnamefont
  {Fisher}},\ }\href {https://doi.org/10.1103/PhysRevB.27.4394} {\bibfield
  {journal} {\bibinfo  {journal} {Phys. Rev. B}\ }\textbf {\bibinfo {volume}
  {27}},\ \bibinfo {pages} {4394} (\bibinfo {year} {1983})}\BibitemShut
  {NoStop}%
\bibitem [{\citenamefont {Thamm}\ \emph {et~al.}(2025)\citenamefont {Thamm},
  \citenamefont {Radhakrishnan}, \citenamefont {Barghathi}, \citenamefont
  {Herdman}, \citenamefont {Biswas}, \citenamefont {Rosenow},\ and\
  \citenamefont {Maestro}}]{ThammEtAl2025}%
  \BibitemOpen
  \bibfield  {author} {\bibinfo {author} {\bibfnamefont {M.}~\bibnamefont
  {Thamm}}, \bibinfo {author} {\bibfnamefont {H.}~\bibnamefont
  {Radhakrishnan}}, \bibinfo {author} {\bibfnamefont {H.}~\bibnamefont
  {Barghathi}}, \bibinfo {author} {\bibfnamefont {C.~M.}\ \bibnamefont
  {Herdman}}, \bibinfo {author} {\bibfnamefont {A.}~\bibnamefont {Biswas}},
  \bibinfo {author} {\bibfnamefont {B.}~\bibnamefont {Rosenow}},\ and\ \bibinfo
  {author} {\bibfnamefont {A.~D.}\ \bibnamefont {Maestro}},\ }\href
  {https://doi.org/10.1103/4xdz-5vq7} {\bibfield  {journal} {\bibinfo
  {journal} {Phys. Rev. Lett.}\ }\textbf {\bibinfo {volume} {135}},\ \bibinfo
  {pages} {116002} (\bibinfo {year} {2025})}\BibitemShut {NoStop}%
\bibitem [{\citenamefont {Hadzibabic}\ \emph {et~al.}(2006)\citenamefont
  {Hadzibabic}, \citenamefont {Kr\"uger}, \citenamefont {Cheneau},
  \citenamefont {Battelier},\ and\ \citenamefont
  {Dalibard}}]{HadzibabicEtAl2006}%
  \BibitemOpen
  \bibfield  {author} {\bibinfo {author} {\bibfnamefont {Z.}~\bibnamefont
  {Hadzibabic}}, \bibinfo {author} {\bibfnamefont {P.}~\bibnamefont
  {Kr\"uger}}, \bibinfo {author} {\bibfnamefont {M.}~\bibnamefont {Cheneau}},
  \bibinfo {author} {\bibfnamefont {B.}~\bibnamefont {Battelier}},\ and\
  \bibinfo {author} {\bibfnamefont {J.}~\bibnamefont {Dalibard}},\ }\href
  {https://doi.org/10.1038/nature04851} {\bibfield  {journal} {\bibinfo
  {journal} {Nature}\ }\textbf {\bibinfo {volume} {441}},\ \bibinfo {pages}
  {1118} (\bibinfo {year} {2006})}\BibitemShut {NoStop}%
\bibitem [{\citenamefont {Sunami}\ \emph {et~al.}(2023)\citenamefont {Sunami},
  \citenamefont {Singh}, \citenamefont {Garrick}, \citenamefont {Beregi},
  \citenamefont {Barker}, \citenamefont {Luksch}, \citenamefont {Bentine},
  \citenamefont {Mathey},\ and\ \citenamefont {Foot}}]{SunamiEtAl2023}%
  \BibitemOpen
  \bibfield  {author} {\bibinfo {author} {\bibfnamefont {S.}~\bibnamefont
  {Sunami}}, \bibinfo {author} {\bibfnamefont {V.~P.}\ \bibnamefont {Singh}},
  \bibinfo {author} {\bibfnamefont {D.}~\bibnamefont {Garrick}}, \bibinfo
  {author} {\bibfnamefont {A.}~\bibnamefont {Beregi}}, \bibinfo {author}
  {\bibfnamefont {A.~J.}\ \bibnamefont {Barker}}, \bibinfo {author}
  {\bibfnamefont {K.}~\bibnamefont {Luksch}}, \bibinfo {author} {\bibfnamefont
  {E.}~\bibnamefont {Bentine}}, \bibinfo {author} {\bibfnamefont
  {L.}~\bibnamefont {Mathey}},\ and\ \bibinfo {author} {\bibfnamefont {C.~J.}\
  \bibnamefont {Foot}},\ }\href {https://doi.org/10.1126/science.abq6753}
  {\bibfield  {journal} {\bibinfo  {journal} {Science}\ }\textbf {\bibinfo
  {volume} {382}},\ \bibinfo {pages} {443} (\bibinfo {year}
  {2023})}\BibitemShut {NoStop}%
\bibitem [{\citenamefont {Weitzel}\ \emph {et~al.}(2023)\citenamefont {Weitzel}
  \emph {et~al.}}]{WeitzelEtAl2023}%
  \BibitemOpen
  \bibfield  {author} {\bibinfo {author} {\bibfnamefont {A.}~\bibnamefont
  {Weitzel}} \emph {et~al.},\ }\href
  {https://doi.org/10.1103/PhysRevLett.131.186002} {\bibfield  {journal}
  {\bibinfo  {journal} {Phys. Rev. Lett.}\ }\textbf {\bibinfo {volume} {131}},\
  \bibinfo {pages} {186002} (\bibinfo {year} {2023})}\BibitemShut {NoStop}%
\bibitem [{\citenamefont {He}\ \emph {et~al.}(2025)\citenamefont {He},
  \citenamefont {Chen}, \citenamefont {Zhen}, \citenamefont {Huang},
  \citenamefont {Parit},\ and\ \citenamefont {Jo}}]{HeEtAl2025}%
  \BibitemOpen
  \bibfield  {author} {\bibinfo {author} {\bibfnamefont {Y.}~\bibnamefont
  {He}}, \bibinfo {author} {\bibfnamefont {Z.}~\bibnamefont {Chen}}, \bibinfo
  {author} {\bibfnamefont {H.}~\bibnamefont {Zhen}}, \bibinfo {author}
  {\bibfnamefont {M.}~\bibnamefont {Huang}}, \bibinfo {author} {\bibfnamefont
  {M.~K.}\ \bibnamefont {Parit}},\ and\ \bibinfo {author} {\bibfnamefont
  {G.-B.}\ \bibnamefont {Jo}},\ }\href {https://doi.org/10.1126/sciadv.adr2715}
  {\bibfield  {journal} {\bibinfo  {journal} {Sci. Adv.}\ }\textbf {\bibinfo
  {volume} {11}},\ \bibinfo {pages} {eadr2715} (\bibinfo {year}
  {2025})}\BibitemShut {NoStop}%
\bibitem [{\citenamefont {Fisher}\ \emph {et~al.}(1972)\citenamefont {Fisher},
  \citenamefont {Ma},\ and\ \citenamefont {Nickel}}]{FisherMaNickel1972}%
  \BibitemOpen
  \bibfield  {author} {\bibinfo {author} {\bibfnamefont {M.~E.}\ \bibnamefont
  {Fisher}}, \bibinfo {author} {\bibfnamefont {S.-K.}\ \bibnamefont {Ma}},\
  and\ \bibinfo {author} {\bibfnamefont {B.~G.}\ \bibnamefont {Nickel}},\
  }\href {https://doi.org/10.1103/PhysRevLett.29.917} {\bibfield  {journal}
  {\bibinfo  {journal} {Phys. Rev. Lett.}\ }\textbf {\bibinfo {volume} {29}},\
  \bibinfo {pages} {917} (\bibinfo {year} {1972})}\BibitemShut {NoStop}%
\bibitem [{\citenamefont {Sak}(1973)}]{Sak1973}%
  \BibitemOpen
  \bibfield  {author} {\bibinfo {author} {\bibfnamefont {J.}~\bibnamefont
  {Sak}},\ }\href {https://doi.org/10.1103/PhysRevB.8.281} {\bibfield
  {journal} {\bibinfo  {journal} {Phys. Rev. B}\ }\textbf {\bibinfo {volume}
  {8}},\ \bibinfo {pages} {281} (\bibinfo {year} {1973})}\BibitemShut {NoStop}%
\bibitem [{\citenamefont {Yamazaki}\ and\ \citenamefont
  {Suzuki}(1977)}]{YamazakiSuzuki1977}%
  \BibitemOpen
  \bibfield  {author} {\bibinfo {author} {\bibfnamefont {Y.}~\bibnamefont
  {Yamazaki}}\ and\ \bibinfo {author} {\bibfnamefont {M.}~\bibnamefont
  {Suzuki}},\ }\href {https://doi.org/10.1143/PTP.57.1886} {\bibfield
  {journal} {\bibinfo  {journal} {Prog. Theor. Phys.}\ }\textbf {\bibinfo
  {volume} {57}},\ \bibinfo {pages} {1886} (\bibinfo {year}
  {1977})}\BibitemShut {NoStop}%
\bibitem [{\citenamefont {Defenu}\ \emph {et~al.}(2023)\citenamefont {Defenu},
  \citenamefont {Donner}, \citenamefont {Macr\`i}, \citenamefont {Pagano},
  \citenamefont {Ruffo},\ and\ \citenamefont {Trombettoni}}]{DefenuEtAl2023}%
  \BibitemOpen
  \bibfield  {author} {\bibinfo {author} {\bibfnamefont {N.}~\bibnamefont
  {Defenu}}, \bibinfo {author} {\bibfnamefont {T.}~\bibnamefont {Donner}},
  \bibinfo {author} {\bibfnamefont {T.}~\bibnamefont {Macr\`i}}, \bibinfo
  {author} {\bibfnamefont {G.}~\bibnamefont {Pagano}}, \bibinfo {author}
  {\bibfnamefont {S.}~\bibnamefont {Ruffo}},\ and\ \bibinfo {author}
  {\bibfnamefont {A.}~\bibnamefont {Trombettoni}},\ }\href
  {https://doi.org/10.1103/RevModPhys.95.035002} {\bibfield  {journal}
  {\bibinfo  {journal} {Rev. Mod. Phys.}\ }\textbf {\bibinfo {volume} {95}},\
  \bibinfo {pages} {035002} (\bibinfo {year} {2023})}\BibitemShut {NoStop}%
\bibitem [{\citenamefont {Giachetti}\ \emph {et~al.}(2021)\citenamefont
  {Giachetti}, \citenamefont {Defenu}, \citenamefont {Ruffo},\ and\
  \citenamefont {Trombettoni}}]{GiachettiEtAl2021}%
  \BibitemOpen
  \bibfield  {author} {\bibinfo {author} {\bibfnamefont {G.}~\bibnamefont
  {Giachetti}}, \bibinfo {author} {\bibfnamefont {N.}~\bibnamefont {Defenu}},
  \bibinfo {author} {\bibfnamefont {S.}~\bibnamefont {Ruffo}},\ and\ \bibinfo
  {author} {\bibfnamefont {A.}~\bibnamefont {Trombettoni}},\ }\href
  {https://doi.org/10.1103/PhysRevLett.127.156801} {\bibfield  {journal}
  {\bibinfo  {journal} {Phys. Rev. Lett.}\ }\textbf {\bibinfo {volume} {127}},\
  \bibinfo {pages} {156801} (\bibinfo {year} {2021})}\BibitemShut {NoStop}%
\bibitem [{\citenamefont {Giachetti}\ \emph {et~al.}(2022)\citenamefont
  {Giachetti}, \citenamefont {Trombettoni}, \citenamefont {Ruffo},\ and\
  \citenamefont {Defenu}}]{GiachettiEtAl2022}%
  \BibitemOpen
  \bibfield  {author} {\bibinfo {author} {\bibfnamefont {G.}~\bibnamefont
  {Giachetti}}, \bibinfo {author} {\bibfnamefont {A.}~\bibnamefont
  {Trombettoni}}, \bibinfo {author} {\bibfnamefont {S.}~\bibnamefont {Ruffo}},\
  and\ \bibinfo {author} {\bibfnamefont {N.}~\bibnamefont {Defenu}},\ }\href
  {https://doi.org/10.1103/PhysRevB.106.014106} {\bibfield  {journal} {\bibinfo
   {journal} {Phys. Rev. B}\ }\textbf {\bibinfo {volume} {106}},\ \bibinfo
  {pages} {014106} (\bibinfo {year} {2022})}\BibitemShut {NoStop}%
\bibitem [{\citenamefont {Walther}\ \emph {et~al.}(2026)\citenamefont
  {Walther}, \citenamefont {Willsher},\ and\ \citenamefont
  {Knolle}}]{WaltherEtAl2026}%
  \BibitemOpen
  \bibfield  {author} {\bibinfo {author} {\bibfnamefont {L.}~\bibnamefont
  {Walther}}, \bibinfo {author} {\bibfnamefont {J.}~\bibnamefont {Willsher}},\
  and\ \bibinfo {author} {\bibfnamefont {J.}~\bibnamefont {Knolle}},\ }\href
  {https://doi.org/10.1103/9y2v-ybdb} {\bibfield  {journal} {\bibinfo
  {journal} {Phys. Rev. Lett.}\ }\textbf {\bibinfo {volume} {136}},\ \bibinfo
  {pages} {227102} (\bibinfo {year} {2026})}\BibitemShut {NoStop}%
\bibitem [{\citenamefont {Dyson}(1969)}]{Dyson1969}%
  \BibitemOpen
  \bibfield  {author} {\bibinfo {author} {\bibfnamefont {F.~J.}\ \bibnamefont
  {Dyson}},\ }\href {https://doi.org/10.1007/BF01645907} {\bibfield  {journal}
  {\bibinfo  {journal} {Commun. Math. Phys.}\ }\textbf {\bibinfo {volume}
  {12}},\ \bibinfo {pages} {91} (\bibinfo {year} {1969})}\BibitemShut {NoStop}%
\bibitem [{\citenamefont {Thouless}(1969)}]{Thouless1969}%
  \BibitemOpen
  \bibfield  {author} {\bibinfo {author} {\bibfnamefont {D.~J.}\ \bibnamefont
  {Thouless}},\ }\href {https://doi.org/10.1103/PhysRev.187.732} {\bibfield
  {journal} {\bibinfo  {journal} {Phys. Rev.}\ }\textbf {\bibinfo {volume}
  {187}},\ \bibinfo {pages} {732} (\bibinfo {year} {1969})}\BibitemShut
  {NoStop}%
\bibitem [{\citenamefont {Fr\"ohlich}\ and\ \citenamefont
  {Spencer}(1982)}]{FrohlichSpencer1982}%
  \BibitemOpen
  \bibfield  {author} {\bibinfo {author} {\bibfnamefont {J.}~\bibnamefont
  {Fr\"ohlich}}\ and\ \bibinfo {author} {\bibfnamefont {T.}~\bibnamefont
  {Spencer}},\ }\href {https://doi.org/10.1007/BF01208373} {\bibfield
  {journal} {\bibinfo  {journal} {Commun. Math. Phys.}\ }\textbf {\bibinfo
  {volume} {84}},\ \bibinfo {pages} {87} (\bibinfo {year} {1982})}\BibitemShut
  {NoStop}%
\bibitem [{\citenamefont {Aizenman}\ \emph {et~al.}(1988)\citenamefont
  {Aizenman}, \citenamefont {Chayes}, \citenamefont {Chayes},\ and\
  \citenamefont {Newman}}]{AizenmanEtAl1988}%
  \BibitemOpen
  \bibfield  {author} {\bibinfo {author} {\bibfnamefont {M.}~\bibnamefont
  {Aizenman}}, \bibinfo {author} {\bibfnamefont {J.~T.}\ \bibnamefont
  {Chayes}}, \bibinfo {author} {\bibfnamefont {L.}~\bibnamefont {Chayes}},\
  and\ \bibinfo {author} {\bibfnamefont {C.~M.}\ \bibnamefont {Newman}},\
  }\href {https://doi.org/10.1007/BF01022985} {\bibfield  {journal} {\bibinfo
  {journal} {J. Stat. Phys.}\ }\textbf {\bibinfo {volume} {50}},\ \bibinfo
  {pages} {1} (\bibinfo {year} {1988})}\BibitemShut {NoStop}%
\bibitem [{\citenamefont {Imbrie}(1982)}]{Imbrie1982}%
  \BibitemOpen
  \bibfield  {author} {\bibinfo {author} {\bibfnamefont {J.~Z.}\ \bibnamefont
  {Imbrie}},\ }\href {https://doi.org/10.1007/BF01403501} {\bibfield  {journal}
  {\bibinfo  {journal} {Commun. Math. Phys.}\ }\textbf {\bibinfo {volume}
  {85}},\ \bibinfo {pages} {491} (\bibinfo {year} {1982})}\BibitemShut
  {NoStop}%
\bibitem [{\citenamefont {Imbrie}\ and\ \citenamefont
  {Newman}(1988)}]{ImbrieNewman1988}%
  \BibitemOpen
  \bibfield  {author} {\bibinfo {author} {\bibfnamefont {J.~Z.}\ \bibnamefont
  {Imbrie}}\ and\ \bibinfo {author} {\bibfnamefont {C.~M.}\ \bibnamefont
  {Newman}},\ }\href {https://doi.org/10.1007/BF01218582} {\bibfield  {journal}
  {\bibinfo  {journal} {Commun. Math. Phys.}\ }\textbf {\bibinfo {volume}
  {118}},\ \bibinfo {pages} {303} (\bibinfo {year} {1988})}\BibitemShut
  {NoStop}%
\bibitem [{\citenamefont {Luijten}\ and\ \citenamefont
  {Me\ss{}ingfeld}(2001)}]{LuijtenMessingfeld2001}%
  \BibitemOpen
  \bibfield  {author} {\bibinfo {author} {\bibfnamefont {E.}~\bibnamefont
  {Luijten}}\ and\ \bibinfo {author} {\bibfnamefont {H.}~\bibnamefont
  {Me\ss{}ingfeld}},\ }\href {https://doi.org/10.1103/PhysRevLett.86.5305}
  {\bibfield  {journal} {\bibinfo  {journal} {Phys. Rev. Lett.}\ }\textbf
  {\bibinfo {volume} {86}},\ \bibinfo {pages} {5305} (\bibinfo {year}
  {2001})}\BibitemShut {NoStop}%
\bibitem [{\citenamefont {Fukui}\ and\ \citenamefont
  {Todo}(2009)}]{FukuiTodo2009}%
  \BibitemOpen
  \bibfield  {author} {\bibinfo {author} {\bibfnamefont {K.}~\bibnamefont
  {Fukui}}\ and\ \bibinfo {author} {\bibfnamefont {S.}~\bibnamefont {Todo}},\
  }\href {https://doi.org/10.1016/j.jcp.2008.12.022} {\bibfield  {journal}
  {\bibinfo  {journal} {J. Comput. Phys.}\ }\textbf {\bibinfo {volume} {228}},\
  \bibinfo {pages} {2629} (\bibinfo {year} {2009})}\BibitemShut {NoStop}%
\bibitem [{\citenamefont {Bhattacharya}(2026)}]{Bhattacharya2026}%
  \BibitemOpen
  \bibfield  {author} {\bibinfo {author} {\bibfnamefont {D.}~\bibnamefont
  {Bhattacharya}},\ }\href {https://arxiv.org/abs/2610.36131} {\bibinfo {title}
  {{Universal Critical Jump for Inverse-Square Ising Ferromagnets}}} (\bibinfo
  {year} {2026}),\ \Eprint {https://arxiv.org/abs/2610.36131}
  {arXiv:2610.36131} \BibitemShut {NoStop}%
\bibitem [{\citenamefont {Anderson}\ and\ \citenamefont
  {Yuval}(1969)}]{AndersonYuval1969}%
  \BibitemOpen
  \bibfield  {author} {\bibinfo {author} {\bibfnamefont {P.~W.}\ \bibnamefont
  {Anderson}}\ and\ \bibinfo {author} {\bibfnamefont {G.}~\bibnamefont
  {Yuval}},\ }\href {https://doi.org/10.1103/PhysRevLett.23.89} {\bibfield
  {journal} {\bibinfo  {journal} {Phys. Rev. Lett.}\ }\textbf {\bibinfo
  {volume} {23}},\ \bibinfo {pages} {89} (\bibinfo {year} {1969})}\BibitemShut
  {NoStop}%
\bibitem [{\citenamefont {Anderson}\ \emph {et~al.}(1970)\citenamefont
  {Anderson}, \citenamefont {Yuval},\ and\ \citenamefont
  {Hamann}}]{AndersonYuvalHamann1970}%
  \BibitemOpen
  \bibfield  {author} {\bibinfo {author} {\bibfnamefont {P.~W.}\ \bibnamefont
  {Anderson}}, \bibinfo {author} {\bibfnamefont {G.}~\bibnamefont {Yuval}},\
  and\ \bibinfo {author} {\bibfnamefont {D.~R.}\ \bibnamefont {Hamann}},\
  }\href {https://doi.org/10.1016/0038-1098(70)90253-X} {\bibfield  {journal}
  {\bibinfo  {journal} {Solid State Commun.}\ }\textbf {\bibinfo {volume}
  {8}},\ \bibinfo {pages} {1033} (\bibinfo {year} {1970})}\BibitemShut
  {NoStop}%
\bibitem [{\citenamefont {Kosterlitz}(1976)}]{Kosterlitz1976}%
  \BibitemOpen
  \bibfield  {author} {\bibinfo {author} {\bibfnamefont {J.~M.}\ \bibnamefont
  {Kosterlitz}},\ }\href {https://doi.org/10.1103/PhysRevLett.37.1577}
  {\bibfield  {journal} {\bibinfo  {journal} {Phys. Rev. Lett.}\ }\textbf
  {\bibinfo {volume} {37}},\ \bibinfo {pages} {1577} (\bibinfo {year}
  {1976})}\BibitemShut {NoStop}%
\bibitem [{\citenamefont {Cardy}(1981)}]{Cardy1981}%
  \BibitemOpen
  \bibfield  {author} {\bibinfo {author} {\bibfnamefont {J.~L.}\ \bibnamefont
  {Cardy}},\ }\href {https://doi.org/10.1088/0305-4470/14/6/017} {\bibfield
  {journal} {\bibinfo  {journal} {J. Phys. A: Math. Gen.}\ }\textbf {\bibinfo
  {volume} {14}},\ \bibinfo {pages} {1407} (\bibinfo {year}
  {1981})}\BibitemShut {NoStop}%
\bibitem [{\citenamefont {Bhattacharjee}\ \emph {et~al.}(1981)\citenamefont
  {Bhattacharjee}, \citenamefont {Chakravarty}, \citenamefont {Richardson},\
  and\ \citenamefont {Scalapino}}]{BhattacharjeeEtAl1981}%
  \BibitemOpen
  \bibfield  {author} {\bibinfo {author} {\bibfnamefont {J.~K.}\ \bibnamefont
  {Bhattacharjee}}, \bibinfo {author} {\bibfnamefont {S.}~\bibnamefont
  {Chakravarty}}, \bibinfo {author} {\bibfnamefont {J.~L.}\ \bibnamefont
  {Richardson}},\ and\ \bibinfo {author} {\bibfnamefont {D.~J.}\ \bibnamefont
  {Scalapino}},\ }\href {https://doi.org/10.1103/PhysRevB.24.3862} {\bibfield
  {journal} {\bibinfo  {journal} {Phys. Rev. B}\ }\textbf {\bibinfo {volume}
  {24}},\ \bibinfo {pages} {3862} (\bibinfo {year} {1981})}\BibitemShut
  {NoStop}%
\bibitem [{\citenamefont {Amit}\ \emph {et~al.}(1980)\citenamefont {Amit},
  \citenamefont {Goldschmidt},\ and\ \citenamefont
  {Grinstein}}]{AmitGoldschmidtGrinstein1980}%
  \BibitemOpen
  \bibfield  {author} {\bibinfo {author} {\bibfnamefont {D.~J.}\ \bibnamefont
  {Amit}}, \bibinfo {author} {\bibfnamefont {Y.~Y.}\ \bibnamefont
  {Goldschmidt}},\ and\ \bibinfo {author} {\bibfnamefont {S.}~\bibnamefont
  {Grinstein}},\ }\href {https://doi.org/10.1088/0305-4470/13/2/024} {\bibfield
   {journal} {\bibinfo  {journal} {J. Phys. A}\ }\textbf {\bibinfo {volume}
  {13}},\ \bibinfo {pages} {585} (\bibinfo {year} {1980})}\BibitemShut
  {NoStop}%
\bibitem [{\citenamefont {Pelissetto}\ and\ \citenamefont
  {Vicari}(2013)}]{PelissettoVicari2013}%
  \BibitemOpen
  \bibfield  {author} {\bibinfo {author} {\bibfnamefont {A.}~\bibnamefont
  {Pelissetto}}\ and\ \bibinfo {author} {\bibfnamefont {E.}~\bibnamefont
  {Vicari}},\ }\href {https://doi.org/10.1103/PhysRevE.87.032105} {\bibfield
  {journal} {\bibinfo  {journal} {Phys. Rev. E}\ }\textbf {\bibinfo {volume}
  {87}},\ \bibinfo {pages} {032105} (\bibinfo {year} {2013})}\BibitemShut
  {NoStop}%
\bibitem [{\citenamefont {Sak}(1977)}]{Sak1977}%
  \BibitemOpen
  \bibfield  {author} {\bibinfo {author} {\bibfnamefont {J.}~\bibnamefont
  {Sak}},\ }\href {https://doi.org/10.1103/PhysRevB.15.4344} {\bibfield
  {journal} {\bibinfo  {journal} {Phys. Rev. B}\ }\textbf {\bibinfo {volume}
  {15}},\ \bibinfo {pages} {4344} (\bibinfo {year} {1977})}\BibitemShut
  {NoStop}%
\bibitem [{\citenamefont {Yamazaki}(1978)}]{Yamazaki1978}%
  \BibitemOpen
  \bibfield  {author} {\bibinfo {author} {\bibfnamefont {Y.}~\bibnamefont
  {Yamazaki}},\ }\href {https://doi.org/10.1016/0378-4371(78)90143-7}
  {\bibfield  {journal} {\bibinfo  {journal} {Physica A}\ }\textbf {\bibinfo
  {volume} {92}},\ \bibinfo {pages} {446} (\bibinfo {year} {1978})}\BibitemShut
  {NoStop}%
\bibitem [{\citenamefont {Honkonen}\ and\ \citenamefont
  {Nalimov}(1989)}]{HonkonenNalimov1989}%
  \BibitemOpen
  \bibfield  {author} {\bibinfo {author} {\bibfnamefont {J.}~\bibnamefont
  {Honkonen}}\ and\ \bibinfo {author} {\bibfnamefont {M.~Y.}\ \bibnamefont
  {Nalimov}},\ }\href {https://doi.org/10.1088/0305-4470/22/6/024} {\bibfield
  {journal} {\bibinfo  {journal} {J. Phys. A}\ }\textbf {\bibinfo {volume}
  {22}},\ \bibinfo {pages} {751} (\bibinfo {year} {1989})}\BibitemShut
  {NoStop}%
\bibitem [{\citenamefont {Defenu}\ \emph {et~al.}(2015)\citenamefont {Defenu},
  \citenamefont {Trombettoni},\ and\ \citenamefont
  {Codello}}]{DefenuTrombettoniCodello2015}%
  \BibitemOpen
  \bibfield  {author} {\bibinfo {author} {\bibfnamefont {N.}~\bibnamefont
  {Defenu}}, \bibinfo {author} {\bibfnamefont {A.}~\bibnamefont
  {Trombettoni}},\ and\ \bibinfo {author} {\bibfnamefont {A.}~\bibnamefont
  {Codello}},\ }\href {https://doi.org/10.1103/PhysRevE.92.052113} {\bibfield
  {journal} {\bibinfo  {journal} {Phys. Rev. E}\ }\textbf {\bibinfo {volume}
  {92}},\ \bibinfo {pages} {052113} (\bibinfo {year} {2015})}\BibitemShut
  {NoStop}%
\bibitem [{\citenamefont {Behan}\ \emph {et~al.}(2017)\citenamefont {Behan},
  \citenamefont {Rastelli}, \citenamefont {Rychkov},\ and\ \citenamefont
  {Zan}}]{BehanEtAl2017}%
  \BibitemOpen
  \bibfield  {author} {\bibinfo {author} {\bibfnamefont {C.}~\bibnamefont
  {Behan}}, \bibinfo {author} {\bibfnamefont {L.}~\bibnamefont {Rastelli}},
  \bibinfo {author} {\bibfnamefont {S.}~\bibnamefont {Rychkov}},\ and\ \bibinfo
  {author} {\bibfnamefont {B.}~\bibnamefont {Zan}},\ }\href
  {https://doi.org/10.1103/PhysRevLett.118.241601} {\bibfield  {journal}
  {\bibinfo  {journal} {Phys. Rev. Lett.}\ }\textbf {\bibinfo {volume} {118}},\
  \bibinfo {pages} {241601} (\bibinfo {year} {2017})}\BibitemShut {NoStop}%
\bibitem [{\citenamefont {Behan}\ \emph {et~al.}(2024)\citenamefont {Behan},
  \citenamefont {Lauria}, \citenamefont {Nocchi},\ and\ \citenamefont {van
  Vliet}}]{BehanEtAl2024}%
  \BibitemOpen
  \bibfield  {author} {\bibinfo {author} {\bibfnamefont {C.}~\bibnamefont
  {Behan}}, \bibinfo {author} {\bibfnamefont {E.}~\bibnamefont {Lauria}},
  \bibinfo {author} {\bibfnamefont {M.}~\bibnamefont {Nocchi}},\ and\ \bibinfo
  {author} {\bibfnamefont {P.}~\bibnamefont {van Vliet}},\ }\href
  {https://doi.org/10.1007/JHEP03(2024)136} {\bibfield  {journal} {\bibinfo
  {journal} {J. High Energy Phys.}\ }\textbf {\bibinfo {volume} {2024}}\bibinfo
   {number} { (3)},\ \bibinfo {pages} {136}}\BibitemShut {NoStop}%
\bibitem [{\citenamefont {Picco}(2012)}]{Picco2012}%
  \BibitemOpen
\bibfield  {number} {  }\bibfield  {author} {\bibinfo {author} {\bibfnamefont
  {M.}~\bibnamefont {Picco}},\ }\href {https://arxiv.org/abs/1207.1018}
  {\bibinfo {title} {{Critical behavior of the Ising model with long range
  interactions}}} (\bibinfo {year} {2012}),\ \Eprint
  {https://arxiv.org/abs/1207.1018} {arXiv:1207.1018} \BibitemShut {NoStop}%
\bibitem [{\citenamefont {Blanchard}\ \emph {et~al.}(2013)\citenamefont
  {Blanchard}, \citenamefont {Picco},\ and\ \citenamefont
  {Rajabpour}}]{BlanchardPiccoRajabpour2013}%
  \BibitemOpen
  \bibfield  {author} {\bibinfo {author} {\bibfnamefont {T.}~\bibnamefont
  {Blanchard}}, \bibinfo {author} {\bibfnamefont {M.}~\bibnamefont {Picco}},\
  and\ \bibinfo {author} {\bibfnamefont {M.~A.}\ \bibnamefont {Rajabpour}},\
  }\href {https://doi.org/10.1209/0295-5075/101/56003} {\bibfield  {journal}
  {\bibinfo  {journal} {Europhys. Lett.}\ }\textbf {\bibinfo {volume} {101}},\
  \bibinfo {pages} {56003} (\bibinfo {year} {2013})}\BibitemShut {NoStop}%
\bibitem [{\citenamefont {Angelini}\ \emph {et~al.}(2014)\citenamefont
  {Angelini}, \citenamefont {Parisi},\ and\ \citenamefont
  {Ricci-Tersenghi}}]{AngeliniEtAl2014}%
  \BibitemOpen
  \bibfield  {author} {\bibinfo {author} {\bibfnamefont {M.~C.}\ \bibnamefont
  {Angelini}}, \bibinfo {author} {\bibfnamefont {G.}~\bibnamefont {Parisi}},\
  and\ \bibinfo {author} {\bibfnamefont {F.}~\bibnamefont {Ricci-Tersenghi}},\
  }\href {https://doi.org/10.1103/PhysRevE.89.062120} {\bibfield  {journal}
  {\bibinfo  {journal} {Phys. Rev. E}\ }\textbf {\bibinfo {volume} {89}},\
  \bibinfo {pages} {062120} (\bibinfo {year} {2014})}\BibitemShut {NoStop}%
\bibitem [{\citenamefont {Br\'{e}zin}\ \emph {et~al.}(2014)\citenamefont
  {Br\'{e}zin}, \citenamefont {Parisi},\ and\ \citenamefont
  {Ricci-Tersenghi}}]{BrezinParisiRicci2014}%
  \BibitemOpen
  \bibfield  {author} {\bibinfo {author} {\bibfnamefont {E.}~\bibnamefont
  {Br\'{e}zin}}, \bibinfo {author} {\bibfnamefont {G.}~\bibnamefont {Parisi}},\
  and\ \bibinfo {author} {\bibfnamefont {F.}~\bibnamefont {Ricci-Tersenghi}},\
  }\href {https://doi.org/10.1007/s10955-014-1081-0} {\bibfield  {journal}
  {\bibinfo  {journal} {J. Stat. Phys.}\ }\textbf {\bibinfo {volume} {157}},\
  \bibinfo {pages} {855} (\bibinfo {year} {2014})}\BibitemShut {NoStop}%
\bibitem [{\citenamefont {Horita}\ \emph {et~al.}(2017)\citenamefont {Horita},
  \citenamefont {Suwa},\ and\ \citenamefont {Todo}}]{HoritaEtAl2017}%
  \BibitemOpen
  \bibfield  {author} {\bibinfo {author} {\bibfnamefont {T.}~\bibnamefont
  {Horita}}, \bibinfo {author} {\bibfnamefont {H.}~\bibnamefont {Suwa}},\ and\
  \bibinfo {author} {\bibfnamefont {S.}~\bibnamefont {Todo}},\ }\href
  {https://doi.org/10.1103/PhysRevE.95.012143} {\bibfield  {journal} {\bibinfo
  {journal} {Phys. Rev. E}\ }\textbf {\bibinfo {volume} {95}},\ \bibinfo
  {pages} {012143} (\bibinfo {year} {2017})}\BibitemShut {NoStop}%
\bibitem [{\citenamefont {Luijten}\ and\ \citenamefont
  {Bl\"ote}(2002)}]{LuijtenBlote2002}%
  \BibitemOpen
  \bibfield  {author} {\bibinfo {author} {\bibfnamefont {E.}~\bibnamefont
  {Luijten}}\ and\ \bibinfo {author} {\bibfnamefont {H.~W.~J.}\ \bibnamefont
  {Bl\"ote}},\ }\href {https://doi.org/10.1103/PhysRevLett.89.025703}
  {\bibfield  {journal} {\bibinfo  {journal} {Phys. Rev. Lett.}\ }\textbf
  {\bibinfo {volume} {89}},\ \bibinfo {pages} {025703} (\bibinfo {year}
  {2002})}\BibitemShut {NoStop}%
\bibitem [{\citenamefont {Xiao}\ \emph {et~al.}(2025)\citenamefont {Xiao},
  \citenamefont {Yao}, \citenamefont {Zhang}, \citenamefont {Fan},\ and\
  \citenamefont {Deng}}]{XiaoEtAl2025}%
  \BibitemOpen
  \bibfield  {author} {\bibinfo {author} {\bibfnamefont {T.}~\bibnamefont
  {Xiao}}, \bibinfo {author} {\bibfnamefont {D.}~\bibnamefont {Yao}}, \bibinfo
  {author} {\bibfnamefont {C.}~\bibnamefont {Zhang}}, \bibinfo {author}
  {\bibfnamefont {Z.}~\bibnamefont {Fan}},\ and\ \bibinfo {author}
  {\bibfnamefont {Y.}~\bibnamefont {Deng}},\ }\href
  {https://doi.org/10.1088/0256-307X/42/7/070002} {\bibfield  {journal}
  {\bibinfo  {journal} {Chin. Phys. Lett.}\ }\textbf {\bibinfo {volume} {42}},\
  \bibinfo {pages} {070002} (\bibinfo {year} {2025})}\BibitemShut {NoStop}%
\bibitem [{\citenamefont {Yao}\ \emph {et~al.}(2025)\citenamefont {Yao},
  \citenamefont {Xiao}, \citenamefont {Zhang}, \citenamefont {Deng},\ and\
  \citenamefont {Fan}}]{YaoEtAl2025}%
  \BibitemOpen
  \bibfield  {author} {\bibinfo {author} {\bibfnamefont {D.}~\bibnamefont
  {Yao}}, \bibinfo {author} {\bibfnamefont {T.}~\bibnamefont {Xiao}}, \bibinfo
  {author} {\bibfnamefont {C.}~\bibnamefont {Zhang}}, \bibinfo {author}
  {\bibfnamefont {Y.}~\bibnamefont {Deng}},\ and\ \bibinfo {author}
  {\bibfnamefont {Z.}~\bibnamefont {Fan}},\ }\href
  {https://doi.org/10.1103/yghs-p5mg} {\bibfield  {journal} {\bibinfo
  {journal} {Phys. Rev. B}\ }\textbf {\bibinfo {volume} {112}},\ \bibinfo
  {pages} {144429} (\bibinfo {year} {2025})}\BibitemShut {NoStop}%
\bibitem [{\citenamefont {Benedetti}\ \emph {et~al.}(2025)\citenamefont
  {Benedetti}, \citenamefont {Lauria}, \citenamefont {Maz\'a\v{c}},\ and\
  \citenamefont {van Vliet}}]{BenedettiLauriaMazacVanVliet2025}%
  \BibitemOpen
  \bibfield  {author} {\bibinfo {author} {\bibfnamefont {D.}~\bibnamefont
  {Benedetti}}, \bibinfo {author} {\bibfnamefont {E.}~\bibnamefont {Lauria}},
  \bibinfo {author} {\bibfnamefont {D.}~\bibnamefont {Maz\'a\v{c}}},\ and\
  \bibinfo {author} {\bibfnamefont {P.}~\bibnamefont {van Vliet}},\ }\href
  {https://doi.org/10.1103/PhysRevLett.134.201602} {\bibfield  {journal}
  {\bibinfo  {journal} {Phys. Rev. Lett.}\ }\textbf {\bibinfo {volume} {134}},\
  \bibinfo {pages} {201602} (\bibinfo {year} {2025})}\BibitemShut {NoStop}%
\bibitem [{\citenamefont {Benedetti}\ \emph {et~al.}(2026)\citenamefont
  {Benedetti}, \citenamefont {Lauria}, \citenamefont {Maz\'a\v{c}},\ and\
  \citenamefont {van Vliet}}]{BenedettiLauriaMazacVanVliet2026}%
  \BibitemOpen
  \bibfield  {author} {\bibinfo {author} {\bibfnamefont {D.}~\bibnamefont
  {Benedetti}}, \bibinfo {author} {\bibfnamefont {E.}~\bibnamefont {Lauria}},
  \bibinfo {author} {\bibfnamefont {D.}~\bibnamefont {Maz\'a\v{c}}},\ and\
  \bibinfo {author} {\bibfnamefont {P.}~\bibnamefont {van Vliet}},\ }\href
  {https://doi.org/10.21468/SciPostPhys.20.2.029} {\bibfield  {journal}
  {\bibinfo  {journal} {SciPost Phys.}\ }\textbf {\bibinfo {volume} {20}},\
  \bibinfo {pages} {029} (\bibinfo {year} {2026})}\BibitemShut {NoStop}%
\bibitem [{\citenamefont {Pagni}\ \emph {et~al.}(2026)\citenamefont {Pagni},
  \citenamefont {Giachetti}, \citenamefont {Trombettoni},\ and\ \citenamefont
  {Defenu}}]{PagniEtAl2026}%
  \BibitemOpen
  \bibfield  {author} {\bibinfo {author} {\bibfnamefont {V.}~\bibnamefont
  {Pagni}}, \bibinfo {author} {\bibfnamefont {G.}~\bibnamefont {Giachetti}},
  \bibinfo {author} {\bibfnamefont {A.}~\bibnamefont {Trombettoni}},\ and\
  \bibinfo {author} {\bibfnamefont {N.}~\bibnamefont {Defenu}},\ }\href
  {https://doi.org/10.1103/2y4k-rvcf} {\bibfield  {journal} {\bibinfo
  {journal} {Phys. Rev. B}\ }\textbf {\bibinfo {volume} {113}},\ \bibinfo
  {pages} {014406} (\bibinfo {year} {2026})}\BibitemShut {NoStop}%
\bibitem [{\citenamefont {Ghosh}\ \emph {et~al.}(2026)\citenamefont {Ghosh},
  \citenamefont {Paulos}, \citenamefont {Suchel},\ and\ \citenamefont
  {Zheng}}]{GhoshEtAl2026}%
  \BibitemOpen
  \bibfield  {author} {\bibinfo {author} {\bibfnamefont {K.}~\bibnamefont
  {Ghosh}}, \bibinfo {author} {\bibfnamefont {M.~F.}\ \bibnamefont {Paulos}},
  \bibinfo {author} {\bibfnamefont {N.}~\bibnamefont {Suchel}},\ and\ \bibinfo
  {author} {\bibfnamefont {Z.}~\bibnamefont {Zheng}},\ }\href
  {https://doi.org/10.1007/JHEP09(2026)079} {\bibfield  {journal} {\bibinfo
  {journal} {J. High Energy Phys.}\ }\textbf {\bibinfo {volume} {2026}}\bibinfo
   {number} { (9)},\ \bibinfo {pages} {079}}\BibitemShut {NoStop}%
\bibitem [{\citenamefont {Nagle}\ and\ \citenamefont
  {Bonner}(1970)}]{NagleBonner1970}%
  \BibitemOpen
\bibfield  {number} {  }\bibfield  {author} {\bibinfo {author} {\bibfnamefont
  {J.~F.}\ \bibnamefont {Nagle}}\ and\ \bibinfo {author} {\bibfnamefont
  {J.~C.}\ \bibnamefont {Bonner}},\ }\href
  {https://doi.org/10.1088/0022-3719/3/2/017} {\bibfield  {journal} {\bibinfo
  {journal} {J. Phys. C}\ }\textbf {\bibinfo {volume} {3}},\ \bibinfo {pages}
  {352} (\bibinfo {year} {1970})}\BibitemShut {NoStop}%
\bibitem [{\citenamefont {Anderson}\ and\ \citenamefont
  {Yuval}(1971)}]{AndersonYuval1971}%
  \BibitemOpen
  \bibfield  {author} {\bibinfo {author} {\bibfnamefont {P.~W.}\ \bibnamefont
  {Anderson}}\ and\ \bibinfo {author} {\bibfnamefont {G.}~\bibnamefont
  {Yuval}},\ }\href {https://doi.org/10.1088/0022-3719/4/5/011} {\bibfield
  {journal} {\bibinfo  {journal} {J. Phys. C}\ }\textbf {\bibinfo {volume}
  {4}},\ \bibinfo {pages} {607} (\bibinfo {year} {1971})}\BibitemShut {NoStop}%
\bibitem [{\citenamefont {Matvienko}(1985)}]{Matvienko1985}%
  \BibitemOpen
  \bibfield  {author} {\bibinfo {author} {\bibfnamefont {G.~V.}\ \bibnamefont
  {Matvienko}},\ }\href {https://www.mathnet.ru/eng/tmf4849} {\bibfield
  {journal} {\bibinfo  {journal} {Theor. Math. Phys.}\ }\textbf {\bibinfo
  {volume} {63}},\ \bibinfo {pages} {635} (\bibinfo {year} {1985})}\BibitemShut
  {NoStop}%
\bibitem [{\citenamefont {Vigfusson}(1986)}]{Vigfusson1986}%
  \BibitemOpen
  \bibfield  {author} {\bibinfo {author} {\bibfnamefont {J.~O.}\ \bibnamefont
  {Vigfusson}},\ }\href {https://doi.org/10.1103/PhysRevB.34.3466} {\bibfield
  {journal} {\bibinfo  {journal} {Phys. Rev. B}\ }\textbf {\bibinfo {volume}
  {34}},\ \bibinfo {pages} {3466} (\bibinfo {year} {1986})}\BibitemShut
  {NoStop}%
\bibitem [{\citenamefont {Glumac}\ and\ \citenamefont
  {Uzelac}(1989)}]{GlumacUzelac1989}%
  \BibitemOpen
  \bibfield  {author} {\bibinfo {author} {\bibfnamefont {Z.}~\bibnamefont
  {Glumac}}\ and\ \bibinfo {author} {\bibfnamefont {K.}~\bibnamefont
  {Uzelac}},\ }\href {https://doi.org/10.1088/0305-4470/22/20/020} {\bibfield
  {journal} {\bibinfo  {journal} {J. Phys. A}\ }\textbf {\bibinfo {volume}
  {22}},\ \bibinfo {pages} {4439} (\bibinfo {year} {1989})}\BibitemShut
  {NoStop}%
\bibitem [{\citenamefont {Cannas}(1995)}]{Cannas1995}%
  \BibitemOpen
  \bibfield  {author} {\bibinfo {author} {\bibfnamefont {S.~A.}\ \bibnamefont
  {Cannas}},\ }\href {https://doi.org/10.1103/PhysRevB.52.3034} {\bibfield
  {journal} {\bibinfo  {journal} {Phys. Rev. B}\ }\textbf {\bibinfo {volume}
  {52}},\ \bibinfo {pages} {3034} (\bibinfo {year} {1995})}\BibitemShut
  {NoStop}%
\bibitem [{\citenamefont {Mart\'inez-Herrera}\ \emph
  {et~al.}(2022)\citenamefont {Mart\'inez-Herrera}, \citenamefont
  {Rodr\'iguez-L\'opez},\ and\ \citenamefont {Sol\'is}}]{MartinezHerrera2022}%
  \BibitemOpen
  \bibfield  {author} {\bibinfo {author} {\bibfnamefont {J.~G.}\ \bibnamefont
  {Mart\'inez-Herrera}}, \bibinfo {author} {\bibfnamefont {O.~A.}\ \bibnamefont
  {Rodr\'iguez-L\'opez}},\ and\ \bibinfo {author} {\bibfnamefont {M.~A.}\
  \bibnamefont {Sol\'is}},\ }\href
  {https://doi.org/10.1016/j.physa.2022.127136} {\bibfield  {journal} {\bibinfo
   {journal} {Physica A}\ }\textbf {\bibinfo {volume} {596}},\ \bibinfo {pages}
  {127136} (\bibinfo {year} {2022})}\BibitemShut {NoStop}%
\bibitem [{\citenamefont {Tower}\ \emph {et~al.}(2026)\citenamefont {Tower},
  \citenamefont {Gassama}, \citenamefont {Eick}, \citenamefont {Zhang},
  \citenamefont {Ding}, \citenamefont {Tobochnik}, \citenamefont {Pelcovits},
  \citenamefont {Kosterlitz},\ and\ \citenamefont {Ling}}]{TowerEtAl2026}%
  \BibitemOpen
  \bibfield  {author} {\bibinfo {author} {\bibfnamefont {O.}~\bibnamefont
  {Tower}}, \bibinfo {author} {\bibfnamefont {A.}~\bibnamefont {Gassama}},
  \bibinfo {author} {\bibfnamefont {J.}~\bibnamefont {Eick}}, \bibinfo {author}
  {\bibfnamefont {H.}~\bibnamefont {Zhang}}, \bibinfo {author} {\bibfnamefont
  {L.}~\bibnamefont {Ding}}, \bibinfo {author} {\bibfnamefont {J.}~\bibnamefont
  {Tobochnik}}, \bibinfo {author} {\bibfnamefont {R.~A.}\ \bibnamefont
  {Pelcovits}}, \bibinfo {author} {\bibfnamefont {J.~M.}\ \bibnamefont
  {Kosterlitz}},\ and\ \bibinfo {author} {\bibfnamefont {X.~S.}\ \bibnamefont
  {Ling}},\ }\href {https://doi.org/10.1103/hym1-lmwt} {\bibfield  {journal}
  {\bibinfo  {journal} {Phys. Rev. E}\ }\textbf {\bibinfo {volume} {114}},\
  \bibinfo {pages} {044128} (\bibinfo {year} {2026})}\BibitemShut {NoStop}%
\bibitem [{\citenamefont {Hunter}\ and\ \citenamefont
  {Baker}(1973)}]{HunterBaker1973}%
  \BibitemOpen
  \bibfield  {author} {\bibinfo {author} {\bibfnamefont {D.~L.}\ \bibnamefont
  {Hunter}}\ and\ \bibinfo {author} {\bibfnamefont {G.~A.}\ \bibnamefont
  {Baker}, \bibfnamefont {Jr.}},\ }\href
  {https://doi.org/10.1103/PhysRevB.7.3346} {\bibfield  {journal} {\bibinfo
  {journal} {Phys. Rev. B}\ }\textbf {\bibinfo {volume} {7}},\ \bibinfo {pages}
  {3346} (\bibinfo {year} {1973})}\BibitemShut {NoStop}%
\bibitem [{\citenamefont {Butera}\ \emph {et~al.}(1989)\citenamefont {Butera},
  \citenamefont {Comi},\ and\ \citenamefont
  {Marchesini}}]{ButeraComiMarchesini1989}%
  \BibitemOpen
  \bibfield  {author} {\bibinfo {author} {\bibfnamefont {P.}~\bibnamefont
  {Butera}}, \bibinfo {author} {\bibfnamefont {M.}~\bibnamefont {Comi}},\ and\
  \bibinfo {author} {\bibfnamefont {G.}~\bibnamefont {Marchesini}},\ }\href
  {https://doi.org/10.1103/PhysRevB.40.534} {\bibfield  {journal} {\bibinfo
  {journal} {Phys. Rev. B}\ }\textbf {\bibinfo {volume} {40}},\ \bibinfo
  {pages} {534} (\bibinfo {year} {1989})}\BibitemShut {NoStop}%
\bibitem [{\citenamefont {Guttmann}(2015)}]{Guttmann2015}%
  \BibitemOpen
  \bibfield  {author} {\bibinfo {author} {\bibfnamefont {A.~J.}\ \bibnamefont
  {Guttmann}},\ }\href {https://doi.org/10.1088/1751-8113/48/4/045209}
  {\bibfield  {journal} {\bibinfo  {journal} {J. Phys. A}\ }\textbf {\bibinfo
  {volume} {48}},\ \bibinfo {pages} {045209} (\bibinfo {year}
  {2015})}\BibitemShut {NoStop}%
\bibitem [{\citenamefont {Rajabpour}(2026)}]{PaperI}%
  \BibitemOpen
  \bibfield  {author} {\bibinfo {author} {\bibfnamefont {M.~A.}\ \bibnamefont
  {Rajabpour}},\ }\href {https://arxiv.org/abs/2610.39815} {\bibinfo {title}
  {{High-temperature expansion of the inverse-square Ising chain in a magnetic
  field: exact coefficients and finite-size reconstruction}}} (\bibinfo {year}
  {2026}),\ \Eprint {https://arxiv.org/abs/2610.39815} {arXiv:2610.39815
  [cond-mat.stat-mech]} \BibitemShut {NoStop}%
\bibitem [{\citenamefont {Fisher}\ and\ \citenamefont
  {Au-Yang}(1979)}]{FisherAuYang1979}%
  \BibitemOpen
  \bibfield  {author} {\bibinfo {author} {\bibfnamefont {M.~E.}\ \bibnamefont
  {Fisher}}\ and\ \bibinfo {author} {\bibfnamefont {H.}~\bibnamefont
  {Au-Yang}},\ }\href {https://doi.org/10.1088/0305-4470/12/10/014} {\bibfield
  {journal} {\bibinfo  {journal} {J. Phys. A: Math. Gen.}\ }\textbf {\bibinfo
  {volume} {12}},\ \bibinfo {pages} {1677} (\bibinfo {year}
  {1979})}\BibitemShut {NoStop}%
\bibitem [{\citenamefont {Hunter}\ and\ \citenamefont
  {Baker}(1979)}]{HunterBaker1979}%
  \BibitemOpen
  \bibfield  {author} {\bibinfo {author} {\bibfnamefont {D.~L.}\ \bibnamefont
  {Hunter}}\ and\ \bibinfo {author} {\bibfnamefont {G.~A.}\ \bibnamefont
  {Baker}, \bibfnamefont {Jr.}},\ }\href
  {https://doi.org/10.1103/PhysRevB.19.3808} {\bibfield  {journal} {\bibinfo
  {journal} {Phys. Rev. B}\ }\textbf {\bibinfo {volume} {19}},\ \bibinfo
  {pages} {3808} (\bibinfo {year} {1979})}\BibitemShut {NoStop}%
\bibitem [{\citenamefont {Guttmann}(1987)}]{Guttmann1987}%
  \BibitemOpen
  \bibfield  {author} {\bibinfo {author} {\bibfnamefont {A.~J.}\ \bibnamefont
  {Guttmann}},\ }\href {https://doi.org/10.1088/0305-4470/20/7/029} {\bibfield
  {journal} {\bibinfo  {journal} {J. Phys. A: Math. Gen.}\ }\textbf {\bibinfo
  {volume} {20}},\ \bibinfo {pages} {1839} (\bibinfo {year}
  {1987})}\BibitemShut {NoStop}%
\bibitem{Wolff1989}
  U.~Wolff, \href{https://doi.org/10.1103/PhysRevLett.62.361}{Phys. Rev. Lett. \textbf{62}, 361 (1989)}.
\bibitem{LuijtenBlote1995}
  E.~Luijten and H.~W.~J.~Bl\"ote, \href{https://doi.org/10.1142/S0129183195000265}{Int. J. Mod. Phys. C \textbf{6}, 359 (1995)}.
\bibitem{WeberMinnhagen1988}
  H.~Weber and P.~Minnhagen, \href{https://doi.org/10.1103/PhysRevB.37.5986}{Phys. Rev. B \textbf{37}, 5986 (1988)}.
\bibitem{Walker1977}
  A.~J.~Walker, \href{https://doi.org/10.1145/355744.355749}{ACM Trans. Math. Softw. \textbf{3}, 253 (1977)}.
\bibitem{Binder1981}
  K.~Binder, \href{https://doi.org/10.1007/BF01293604}{Z. Phys. B \textbf{43}, 119 (1981)}.
\end{thebibliography}
\end{document}